\documentclass[twocolumn,preprintnumbers,amsmath,amssymb,prb,aps]{revtex4-2}

\usepackage{graphicx}
\usepackage{epstopdf}
\usepackage{dcolumn}
\usepackage{bm}
\usepackage{textcomp}
\usepackage{array}
\usepackage{makecell}
\usepackage{booktabs}
\usepackage{xfrac}
\usepackage{mathtools}
\usepackage[caption=false,labelformat=parens]{subfig}
\usepackage{hyperref}
\DeclareUnicodeCharacter{0301}{\'{}}

\hypersetup{
    colorlinks=true,
    linkcolor=blue,
    citecolor=blue,
    filecolor=blue,
    urlcolor=blue,
    pdftitle={nrjthakur}
}

\begin{document}

\title{Challenges in Bridging Theoretical and Experimental Band-Gap Determination Techniques: A Study Using LiXSb (X = Zn, Mg)}
\author{Neeraj Thakur}
\altaffiliation{\href{mailto:neerajthak74@gmail.com}{neerajthak74@gmail.com}}
\author{Sudhir K. Pandey}
\altaffiliation{\href{mailto:sudhir@iitmandi.ac.in}{sudhir@iitmandi.ac.in}}
\affiliation{School of Mechanical and Materials Engineering, Indian Institute of Technology Mandi, Kamand - 175075, India}
\date{\today}

\begin{abstract}
Accurate determination of the band gap is essential for understanding the physical properties of materials and assessing their potential applications. However, it remains a challenging problem from both theoretical and experimental perspectives and continues to be an active area of research. Here, we investigate the band gaps of LiXSb (X = Zn, Mg) using different levels of electronic-structure theory. Within DFT, the functional-dependent equilibrium volumes lead to variations in the band energies, particularly at the \(\Gamma\), L, and X points, resulting in different predictions of the band-gap nature, especially for LiZnSb. This highlights the limitations of relying on a single exchange-correlation functional to establish the band-gap nature, even when optimized structural parameters are used. In contrast, the relative ordering of the quasiparticle (QP) band energies obtained from \(G_0W_0\) exhibits lower volume sensitivity, resulting in consistent predictions of an indirect band gap for both materials. For the lowest unoccupied band, the largest QP correction occurs at the \(\Gamma\) point, followed by L and X. Qualitatively, the larger QP corrections correlate with the difference between \(\Sigma_X\) and \(V_{\mathrm{XC}}\), as well as with the degree of \(s\)-character. Among the occupied bands, the Sb(5s)-dominated band in both compounds exhibits \(Z_{nk}\) values approximately 0.3--0.8 lower than those of the other occupied bands, together with the largest \(\mathrm{Im}(\Sigma_C)\). Furthermore, Tauc and Arrhenius analyses of the theoretically calculated absorption coefficients and electrical conductivities, respectively, show that Tauc analysis can overestimate the fundamental band gap by up to a factor of two, whereas Arrhenius estimates deviate by only 2--5\% over lower-temperature ranges. Both analyses are sensitive to their respective fitting ranges, while Tauc estimates are additionally influenced by the features of the underlying energy dispersions. Our analysis suggests that theoretical predictions should preferably be benchmarked against estimates obtained from electrical conductivity measurements of pure, intrinsic samples at low temperatures rather than against those derived from optical measurements.
\end{abstract}
%******************************************************** Introduction ************************************************************
\maketitle
\section{Introduction}

The band gap is a fundamental property of semiconductors and insulators that plays a crucial role in determining their electronic, optical, thermal, and optoelectronic behaviour. For these materials, the fundamental band gap is defined as the energy difference between the conduction-band minimum (CBM) and the valence-band maximum (VBM). From a many-body perspective, it corresponds to the difference between the electron-addition and electron-removal energies of an \(N\)-electron system\cite{dftofbandgap,review1}. Different experimental techniques and theoretical approaches\cite{methods,methods1} employed to determine and predict the band gap often yield different values\cite{hinuma2014band}. Such discrepancies become particularly important when assessing the potential of materials for technological applications. In photovoltaic and thermoelectric applications, for instance, the predicted device performance can depend sensitively on the band gap, making its accurate determination important for reliable assessments of material suitability\cite{intro1,intro2,intro3}. Although the concept of a band gap may appear straightforward, its physical interpretation is often misunderstood, and its accurate determination remains a challenging task at both experimental and theoretical levels.

Density functional theory (DFT), a widely used framework for calculating the ground-state properties of materials, is known to underestimate the band gaps of semiconductors and insulators, a limitation commonly referred to as the ``band-gap problem''\cite{dftofbandgap}. The eigenvalues and eigenstates obtained within the Kohn--Sham (KS) formulation do not represent the true quasiparticle (QP) energies; therefore, the energy difference between the CBM and the VBM does not generally correspond to the fundamental band gap\cite{review1,mot1}. The fundamental band gap is an excited-state property associated with electron-addition and electron-removal processes. These processes involve changes in the electronic structure upon the addition or removal of an electron, which cannot be fully described within the conventional KS framework. Various approaches have been developed to improve band-gap predictions within DFT. These include DFT-1/2\cite{dft1/2}, DFT+$U$\cite{dft+u}, the $\Delta$SCF method\cite{delta-scf}, the modified Becke--Johnson (mBJ) potential\cite{mbj}, HLE17\cite{hle17}, and hybrid functionals such as HSE06\cite{hybrid1} and PBE0\cite{hybrid2}. Among these, the modified Becke--Johnson (mBJ) potential\cite{mbj,mbj2} is widely used because of its relatively low computational cost and its ability to provide band-gap predictions comparable in accuracy to those obtained using hybrid functionals and the \(G_0W_0\) method for many materials. Nevertheless, the Green's-function-based single-shot \(G_0W_0\) method provides a more direct approach to calculating QP energies and is widely used to determine the fundamental band gaps of materials\cite{gw}. It accounts for dynamical exchange and correlation effects through the self-energy operator, thereby providing QP corrections to the KS energies.

Experimental determination of the band gap is performed using direct or indirect techniques\cite{methods,methods1}. Direct techniques, such as photoemission and inverse photoemission spectroscopy, probe occupied and unoccupied electronic states and allow the band structure to be determined directly\cite{methods2}, thereby providing an estimate of the QP band gap in accordance with its definition\cite{dftofbandgap}. These experimental values are directly comparable to the QP gap obtained from \(G_0W_0\)\cite{review1}. However, these techniques are expensive and not readily accessible. Consequently, indirect techniques are commonly used to estimate the band gap from experimentally measured quantities, primarily through optical and transport measurements\cite{methods,methods1}. From optical measurements, the Tauc quantity is obtained using the absorption coefficient or the equivalent Kubelka--Munk (KM) function, which is estimated from reflectance or transmittance spectra based on certain assumptions\cite{tauc}. This quantity is then plotted as a function of incident photon energy\cite{methods,methods2}, and the band gap is obtained by extrapolating the linear region near the absorption edge to the energy axis. The conclusions, however, may depend on the sample thickness and may also be affected by various experimental conditions\cite{tauc,tauc2,tauc3,methods2}. Moreover, even when close in value, gaps obtained from Tauc analysis and fundamental band gaps represent different physical quantities, as the former involve neutral excitations while the latter involve electron-addition and electron-removal processes and should therefore not be compared directly. Another widely used approach is Arrhenius analysis of temperature-dependent electrical conductivity, plotted as a function of \(T^{-1}\). The slope of the linear region over a selected temperature range provides the activation energy, from which the band gap is estimated\cite{methods,methods1,ashcroft1976solid}. Electrical transport involves the motion of charge carriers within the material, which limits its direct comparison with the QP band gap as defined above. Nevertheless, even when these experimentally estimated gaps are compared with DFT-calculated KS gaps, caution is required because the two approaches may not account for the same physical effects. For instance, excitonic effects, phonon-assisted transitions, and Urbach tails\cite{urbach1,urbach2} arising from disorder or impurities can influence the optical absorption edge, whereas conventional DFT calculations based on an ideal periodic crystal may not adequately capture these contributions. Similarly, temperature-induced disorder, defects, and carrier-scattering mechanisms can influence electrical conductivity and, consequently, the activation energy extracted from an Arrhenius analysis\cite{methods,ashcroft1976solid}. These effects are generally not fully accounted for in conventional DFT calculations. Therefore, the experimentally estimated gaps may differ from the energy difference between the lowest unoccupied and highest occupied KS states, even when both are intended to represent the band gap of the same material.

It is common practice to benchmark theoretical approaches, including exchange--correlation functionals, computational codes, and machine-learning models for band-gap predictions, against available experimental results\cite{bench1,bench2,bench3}, most of which are derived from indirect methods. As discussed above, photoemission and inverse photoemission spectroscopies provide access to electron-removal and electron-addition energies, respectively, whereas optical and transport measurements probe different physical processes. Consequently, the resulting band-gap energies may not necessarily correspond to the same physical quantity, warranting caution when comparing theoretical predictions with experimental results and vice versa.

In this context, the present study aims to understand the aforementioned issues through DFT and beyond-DFT calculations. For this purpose, two ternary half-Heusler compounds are selected, both of which have been studied theoretically as well as experimentally\cite{1,2,4,5,6,7,8,9,10,11}. Interestingly, a study by Andreea Beleanu et al.\cite{2} reported estimates of the band gap of LiMgSb based on optical and transport measurements. While LiZnSb has generally been reported to exhibit a direct band gap and LiMgSb an indirect one, different studies have reported considerable variations in their band-gap values and, in some cases, even in their band-gap characters\cite{1,2,4,5,6,7,8,9,10,11}. Furthermore, these studies have predicted these compounds as potential candidates for thermoelectric, photovoltaic, and optoelectronic applications\cite{1,7,8,9,10}. However, these applications are sensitive to band-gap values, making their accurate determination important. Hence, these compounds provide interesting case studies for examining the challenges associated with theoretical and experimental band-gap determination.

The present work is organized around two main objectives. The first is to investigate the structural and electronic properties, including the band gaps and band structures, of both compounds using different levels of theory. In particular, we examine the sensitivity of these properties to the choice of exchange--correlation functional by comparing LDA, PBE, and PBEsol calculations using their respective optimized structural parameters. This highlights that well-converged calculations based on a single functional may not always provide a reliable description. We further extend the investigation using the mBJ potential and the $G_0W_0$ approximation. Finally, we analyze the self-energy components within $G_0W_0$ to understand their contributions to the quasiparticle energies and the resulting corrections to the KS eigenvalues.

The second objective is to examine the validity of comparing theoretically calculated fundamental band gaps with those estimated from optical and transport properties. For this purpose, Tauc and Arrhenius analyses are performed on the theoretically calculated optical absorption coefficients and electrical conductivities, respectively. Since these properties are calculated using the underlying electronic structure, it is interesting to examine how closely the resulting estimates approach the calculated fundamental band gaps. Furthermore, since the calculations are performed for ideal crystalline systems, the resulting data are free from impurity- and disorder-related effects, providing an ideal framework for investigating the discrepancies associated with these estimation procedures. To the best of our knowledge, such a systematic investigation has not been reported previously and is expected to provide useful insights into the interpretation of band-gap estimates obtained from different physical properties and their relation to the fundamental quasiparticle gap.

%*****************************************Computational***********************************************************************
\section{Computational details}
First-principles calculations are performed using the EXCITING code~\cite{exe}, a full-potential all-electron code that employs the LAPW+lo (linearized augmented plane-wave plus local orbital) basis set to solve the KS equations. The KS eigenstates and eigenvalues are calculated using the LDA (PW)~\cite{lda}, GGA-PBE~\cite{pbe}, and PBEsol~\cite{sol} functionals with a k-point mesh of $10\times10\times10$. In addition, the modified Becke--Johnson (mBJ) potential~\cite{mbj,mbj2} is employed using the WIEN2k code~\cite{wien}. More accurate quasiparticle (QP) energies and band gaps corresponding to elementary electronic excitations~\cite{lstat2} are obtained using the single-shot $G_0W_0$~\cite{gw,gw1} method using $6\times6\times6$ q-point mesh, 100 empty states, and 12 frequency grid points. Convergence with respect to the $\mathbf{q}$-point grid ($ngridq$), the number of empty states ($nempty$), and the number of frequency-grid points ($nomeg$) was tested, and the results are presented in Sec.~II of the Supplemental Material (SM).

The absorption coefficient is calculated within the independent-particle approximation (IPA) using three sets of electronic states: (i) the KS eigenvalues and eigenstates obtained using PBEsol; (ii) the PBEsol KS energies corrected using a scissor operator to reproduce the corresponding $G_0W_0$ band gap; and (iii) the quasiparticle (QP) energies obtained from $G_0W_0$ calculations based on PBEsol. The calculations are performed using a $5\times5\times5$ $k$-point mesh and a $5\times5\times5$ $q$-point mesh, together with a shifted $k$-point grid defined by $\mathrm{vkloff}=(0.097,\,0.273,\,0.493)$. The dielectric screening is constructed using 80 unoccupied states, while full screening is obtained by including 100 unoccupied states. Furthermore, $\mathrm{gqmax}=3.0$, an energy range of $0.0$--$0.5$~Hartree sampled using 1500 energy points, and a Lorentzian broadening of $200$~meV are employed. Optical transitions are evaluated by considering transitions from the 12 highest occupied bands to the first 20 unoccupied bands for both compounds.

Electrical conductivity is calculated by solving the linearized Boltzmann transport equation within the constant relaxation time approximation (CRTA), as implemented in \textsc{exciting}\cite{exe}. The calculations are performed assuming a constant relaxation time of 10~fs, an energy window of $\pm 0.5$~eV around the Fermi level, and a dense $50\times50\times50$ \textit{k}-point mesh. Temperature-dependent electrical conductivity is calculated over the range of 160--1000~K in steps of 10~K.

%************ Result and discussion ************************************** 

\section{Results and discussion}
\subsection{\label{sec:level2}Structural properties}
\begin{figure}[h]
    \centering
    \includegraphics[width=0.28\textwidth]{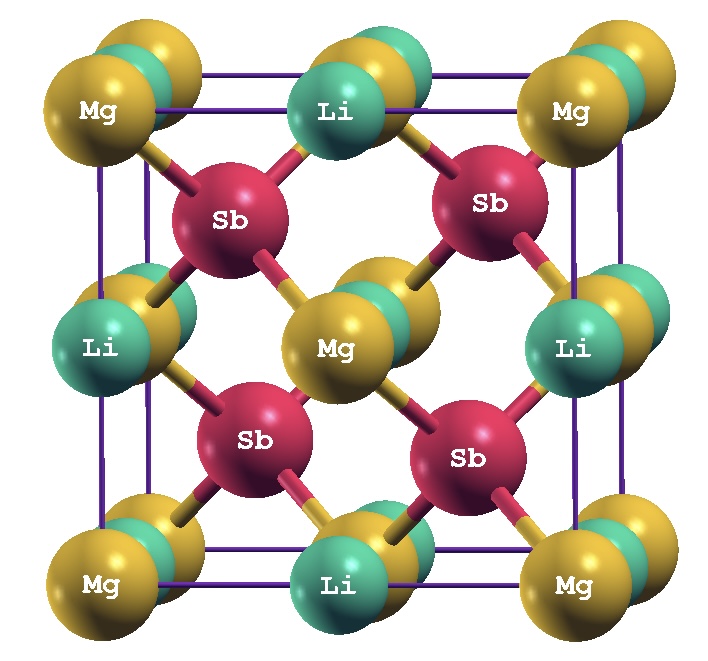}
    \caption{Optimized conventional unit cell of LiMgSb. In LiZnSb, the Mg atoms are replaced by Zn atoms.}
    \label{fig:fig1}
\end{figure}

LiZnSb and LiMgSb, two half-Heusler compounds that belong to the class of Nowotny–Juza compounds, are found to crystallize in the MgAgAs-type crystal structure with space group $F\bar{4}3m$ (No.~216)~\cite{5}. The atoms Li, X (X:Zn,Mg) and Sb are at atomic positions 4b(1/2,1/2,1/2), 4a(0,0,0) and 4c(1/4,1/4,1/4), respectively\cite{4}. The corresponding crystal structure has been shown in figure~\ref{fig:fig1}. 

The equilibrium lattice constants are obtained by fitting the calculated total energies as a function of the primitive-cell volume to the third-order Birch--Murnaghan equation of state~\cite{bm}. The optimized lattice constants obtained using LDA, PBE, and PBEsol are listed in Table~\ref{table1}. In general, LDA underestimates the lattice constants, whereas PBE tends to overestimate them. PBEsol generally provides lattice constants that lie between those obtained using LDA and PBE and is believed to give more accurate lattice constants than LDA and PBE~\cite{lc1,lc2,lc3,lc4,lc5}. However, for LiZnSb, the lattice constant obtained using LDA is closest to the experimental value of 6.23~\AA\ obtained from Rietveld refinement~\cite{1}. For LiMgSb, on the other hand, the lattice constant obtained using PBEsol is closer to the experimental values, which lie in the range of 6.259--6.622~\AA\ and were obtained using methods involving XRD, neutron diffraction~\cite{2,3}.

Most of the discussion is based on the PBEsol functional, as experimental studies are available for LiMgSb and the lattice constant obtained using PBEsol is closer to the experimental values. However, calculations were performed using all three functionals and are discussed wherever necessary; otherwise, the corresponding results are provided in the SM. Furthermore, the dynamical stability and phonon dispersions were also calculated and are shown in Fig.~S1 of the SM. The absence of imaginary phonon frequencies in both LiZnSb and LiMgSb confirms their dynamical stability.

\begin{table}[htbp]
\centering
\renewcommand{\arraystretch}{1.15}
\begin{tabular}{|c|c|c|}
\hline
\textbf{Functional} & \makecell{\textbf{LiZnSb}\\(\AA)} & \makecell{\textbf{LiMgSb}\\(\AA)} \\
\hline
\textbf{LDA}    & 6.217$^{a}$ & 6.519$^{b}$ \\
\textbf{PBE}    & 6.322$^{c}$ & 6.672$^{d}$ \\
\textbf{PBEsol} & 6.301      & 6.610$^{e}$ \\
\hline
\end{tabular}

\caption{\textbf{Optimized lattice constants for LiXSb (X = Zn, Mg) half-Heusler compounds.} Experimental lattice constants are 6.23~\AA\ for LiZnSb~\cite{1} and 6.628~\AA, 6.622~\AA, and 6.259~\AA\ for LiMgSb~\cite{2,3}. Previous theoretical values are: $^{a}$ 6.220~\AA~\cite{5}, $^{b}$ 6.523~\AA~\cite{5}, $^{c}$ 6.41~\AA~\cite{4,5,11} and 6.4106~\AA~\cite{8}, $^{d}$ 6.664~\AA~\cite{5}, 6.61~\AA~\cite{9}, 6.589~\AA~\cite{10}, and 6.63~\AA~\cite{11}, and $^{e}$ 6.61~\AA~\cite{6}.}
\label{table1}
\end{table}

%*************** Electronic Properties***********************

\subsection{\label{sec:level2}Bandgaps from DFT}

The band gap is defined as the difference between the ionization potential ($I$) and electron affinity ($A$), which can also be expressed as $E_g = I-A=(E_{N-1}-E_N)-(E_N-E_{N+1})$\cite{dftofbandgap}. Here, $E_M$ represents the energy of an $M$-electron system. It has long been known that the KS formulation of DFT, although highly effective for describing ground-state properties, is not capable of accurately predicting the band gaps of insulators and semiconductors. Even though DFT is not an excited-state theory, it is widely used among the community to predict the band gaps of materials and study their associated properties. Through these two compounds, LiXSb (X = Zn, Mg), we aim to demonstrate the reliability of DFT-calculated band gaps and examine whether it is appropriate to compare these values directly with experimental results.

For this purpose, we have obtained band gaps using the LDA, PBE, and PBEsol functionals at their respective optimized lattice parameters (Table~\ref{table1}). This approach highlights the functional dependence of DFT-calculated band gaps and emphasizes the need for caution when following the common practice of optimizing the lattice parameter using some functional and subsequently using it to calculate other properties. The presence of the heavy element Sb in both compounds can give rise to significant relativistic effects; therefore, spin–orbit coupling (SOC) is also included at all levels of calculation. The corresponding band-gap values are summarized in Table~\ref{tab:bandgap_dft}.

\begin{table*}[htbp]
\caption{
Calculated band gaps of LiZnSb and LiMgSb using different exchange-correlation functionals at the DFT level, compared with previously reported values.
$^{a}$ Ref.~\cite{1},
$^{b}$ Ref.~\cite{5},
$^{c}$ Ref.~\cite{7},
$^{d}$ Ref.~\cite{9},
$^{e}$ Ref.~\cite{10},
$^{f}$ Ref.~\cite{11}.
}
\label{tab:bandgap_dft}

\begin{ruledtabular}
\begin{tabular}{lcccccc}
& \multicolumn{3}{c}{\textbf{LiZnSb}}
& \multicolumn{3}{c}{\textbf{LiMgSb}} \\

& \multicolumn{2}{c}{\textbf{Present work}}
& \textbf{Prev. work}
& \multicolumn{2}{c}{\textbf{Present work}}
& \textbf{Prev. work} \\

& \multicolumn{2}{c}{\textbf{(eV)}}
& \textbf{(eV)}
& \multicolumn{2}{c}{\textbf{(eV)}}
& \textbf{(eV)} \\

\textbf{Functional}
& $\Gamma-\Gamma$
& $\Gamma-X$
& 
& $\Gamma-X$
& $\Gamma-\Gamma$
& \\[2pt]
\hline

LDA & 0.84 & 0.80 & 0.82$^{b}$ & 1.10 & 1.88 & 1.09$^{b}$ \\[3pt]

LDA+SOC & 0.60 & 0.57 & --- & 0.88 & 1.66 & --- \\[3pt]

PBE & 0.56 & 1.04 & 0.54$^{a,c}$, 0.57$^{b}$ & 1.23 & 1.68 & 1.07$^{f}$, 1.10$^{d}$, 1.20$^{b}$ \\[3pt]

PBE+SOC & 0.35 & 0.82 & 0.33$^{e}$ & 1.03 & 1.48 & 0.86$^{f}$ \\[3pt]

PBEsol & 0.75 & 0.86 & --- & 1.11 & 1.74 & --- \\[3pt]

PBEsol+SOC & 0.52 & 0.63 & --- & 0.91 & 1.53 & ---  \\

\end{tabular}
\end{ruledtabular}
\end{table*}

For LiZnSb, LDA yields an indirect fundamental band gap of 0.80~eV, with the VBM and CBM located at the $\Gamma$ and X points, respectively. This is inconsistent with the direct fundamental band gap of 0.82~eV ($\Gamma$--$\Gamma$) reported by D.~Guendouz \textit{et al.}~\cite{5} using LDA on PBE optimized lattice constant. PBE and PBEsol, on the other hand, yield direct fundamental band gaps of 0.56~eV and 0.75~eV, respectively, at the $\Gamma$ point. Further, the inclusion of SOC, while preserving the nature of the band gap, reduces the band gap in all cases (Table~\ref{tab:bandgap_dft}). These results demonstrate that the choice of exchange--correlation functional and the corresponding optimized lattice parameters can influence not only the magnitude but also the nature of the fundamental band gap.

Unlike LiZnSb, LiMgSb exhibits an indirect fundamental band gap ($\Gamma$--X) for all three functionals and the inclusion of SOC further reduces the band-gap values by around 0.2~eV in all cases  (Table~\ref{tab:bandgap_dft}) while preserving the nature of the fundamental gap. Thus, our calculations consistently identify LiMgSb as an indirect-gap semiconductor. The calculated values are in good agreement with most previously reported theoretical results (Table~\ref{tab:bandgap_dft}), except those of S.~Idrissi \textit{et al.}~\cite{10}, who reported a direct band gap of 1.1~eV using the GGA-PBE functional. This value was compared with the direct optical gap of 0.9~eV obtained from optical diffuse-reflectance measurements, as reported by Andreea Beleanu \textit{et al.}~\cite{2}. However, our calculations do not support this direct-gap assignment. Although the experimentally reported value is relatively close to our calculated KS indirect gap, the calculated direct gaps (Table~\ref{tab:bandgap_dft}) are substantially larger. This discrepancy highlights the ambiguity in directly comparing band-gap values obtained from different theoretical and experimental approaches. In the following sections, we examine the physical basis and validity of such comparisons.

Next, it is important to understand why LDA, PBE, and PBEsol predict different band-gap natures for LiZnSb, even when evaluated at their respective optimized lattice constants. LDA predicts an indirect gap ($\Gamma$--X), whereas PBE and PBEsol yield direct gaps at $\Gamma$, with their second conduction-band minimum located at L and X, respectively. To determine whether these differences originate from the choice of exchange--correlation functional or from the corresponding equilibrium volumes, cross-functional calculations were performed. Interestingly, all three functionals predict an indirect fundamental band gap at the LDA-optimized lattice constant, whereas direct band gaps are obtained at the PBE- and PBEsol-optimized lattice constants (Fig.~S8 of the SM). For the PBEsol-optimized lattice constant, for instance, the maximum change in the band gap among the different functionals is just $\approx14\%$. Using the PBEsol functional at the LDA lattice constant ($\approx1.32\%$ smaller than the PBEsol-optimized lattice constant) changes the band gap by just $1.67\%$, whereas the same calculation using the PBE lattice constant ($\approx0.33\%$ larger than the PBEsol-optimized lattice constant) changes the band gap by $\approx33\%$. These observations indicate that the band gap in LiZnSb is more sensitive to changes in the lattice constant than to the choice of exchange--correlation functional.

Similar behaviour is also observed in the band energies at the L, $\Gamma$, and X points, where the effect of volume (or lattice constant; Fig.~S8, SM) dominates over the choice of exchange--correlation functional (Fig.~S9, SM). Taking the smallest lattice constant, obtained using LDA, as a reference, increases of $4.11\%$ and $5.15\%$ in volume are observed for the PBEsol- and PBE-optimized lattice constants, respectively. For these lattice constants, the shifts in the band energies of the lowest unoccupied band are calculated by shifting the VBM to the Fermi energy and are tabulated in Table~\ref{tab:volume_bandshift_zn}. Here, negative and positive values indicate that the energy has decreased and increased, respectively, with respect to that at the smallest volume. As the volume increases, the lowest-lying conduction-band energies at the $\Gamma$ and L points decrease, whereas those at the X point increase. The band energies at the $\Gamma$ point are most sensitive to changes in the lattice constant, followed by those at the L and X points. Since the energies at these three symmetry points lie within a range of 0.15~eV, the upward and downward shifts resulting from changes in the lattice constant are responsible for the different band-gap natures predicted by different functionals.

\begin{table}[htbp]
    \centering
    \caption{Percentage increases in volume and corresponding shifts in the band energies at the L, $\Gamma$, and X points of LiZnSb relative to their respective values at the LDA volume.}
    \label{tab:volume_bandshift_zn}
    \begin{tabular}{c ccc}
        \hline\hline
        Volume increase (\%) & $\Delta E_L$ (eV) 
        & $\Delta E_{\Gamma}$ (eV) & $\Delta E_X$ (eV) \\
        \hline
        0.00 & 0.000 & 0.000 & 0.000 \\
        4.11 & -0.095 & -0.211 & 0.075 \\
        5.15 & -0.209 & -0.464 & 0.163 \\
        \hline\hline
    \end{tabular}
\end{table}

The same analysis was also performed for LiMgSb, as shown in Fig.~S10 of the SM. Similar behaviour is observed at the $\Gamma$, L, and X points, with the energy of the lowest conduction band increasing with decreasing volume at $\Gamma$ and L, while decreasing at X. The magnitudes of these energy shifts with changes in the lattice constant, as tabulated in Table~ST1 of the SM, are comparable to those in LiZnSb. However, these shifts do not affect the nature of the fundamental band gap in LiMgSb, suggesting that its band-gap nature is less sensitive to volume changes than that of LiZnSb. This difference in sensitivity can be attributed to the larger energy separation between the conduction-band states at the three k-points in LiMgSb. The energy differences between $\Gamma$ and X and between $\Gamma$ and L are 1.26~eV and 0.27~eV, respectively. In comparison, these differences are only 0.13~eV and 0.1~eV, respectively, in LiZnSb.

\begin{figure*}[htbp]
\centering

\begin{minipage}{0.45\textwidth}
    \centering
    \includegraphics[width=\linewidth]{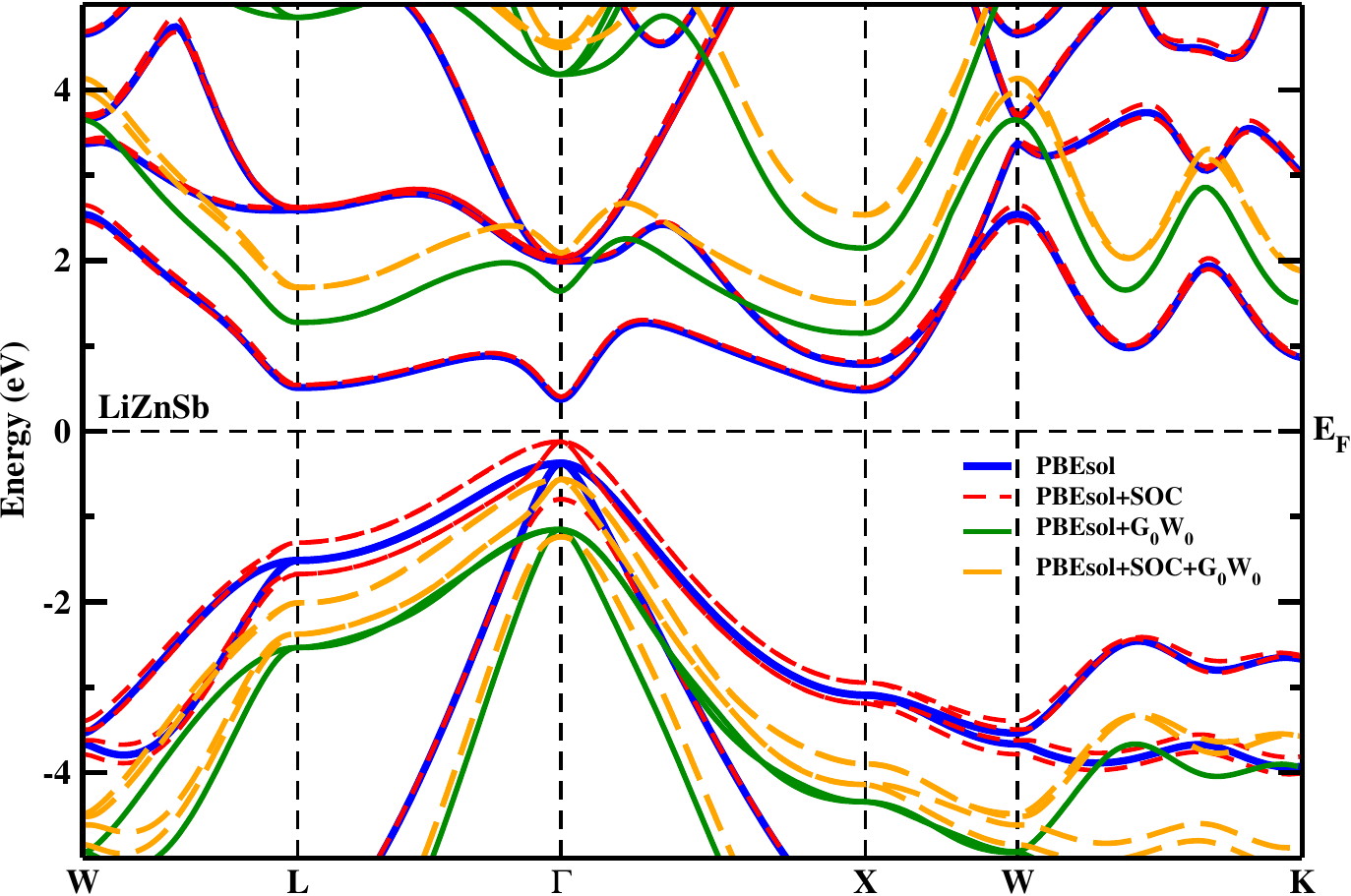}
    
    (a) LiZnSb
\end{minipage}
\hfill
\begin{minipage}{0.45\textwidth}
    \centering
    \includegraphics[width=\linewidth]{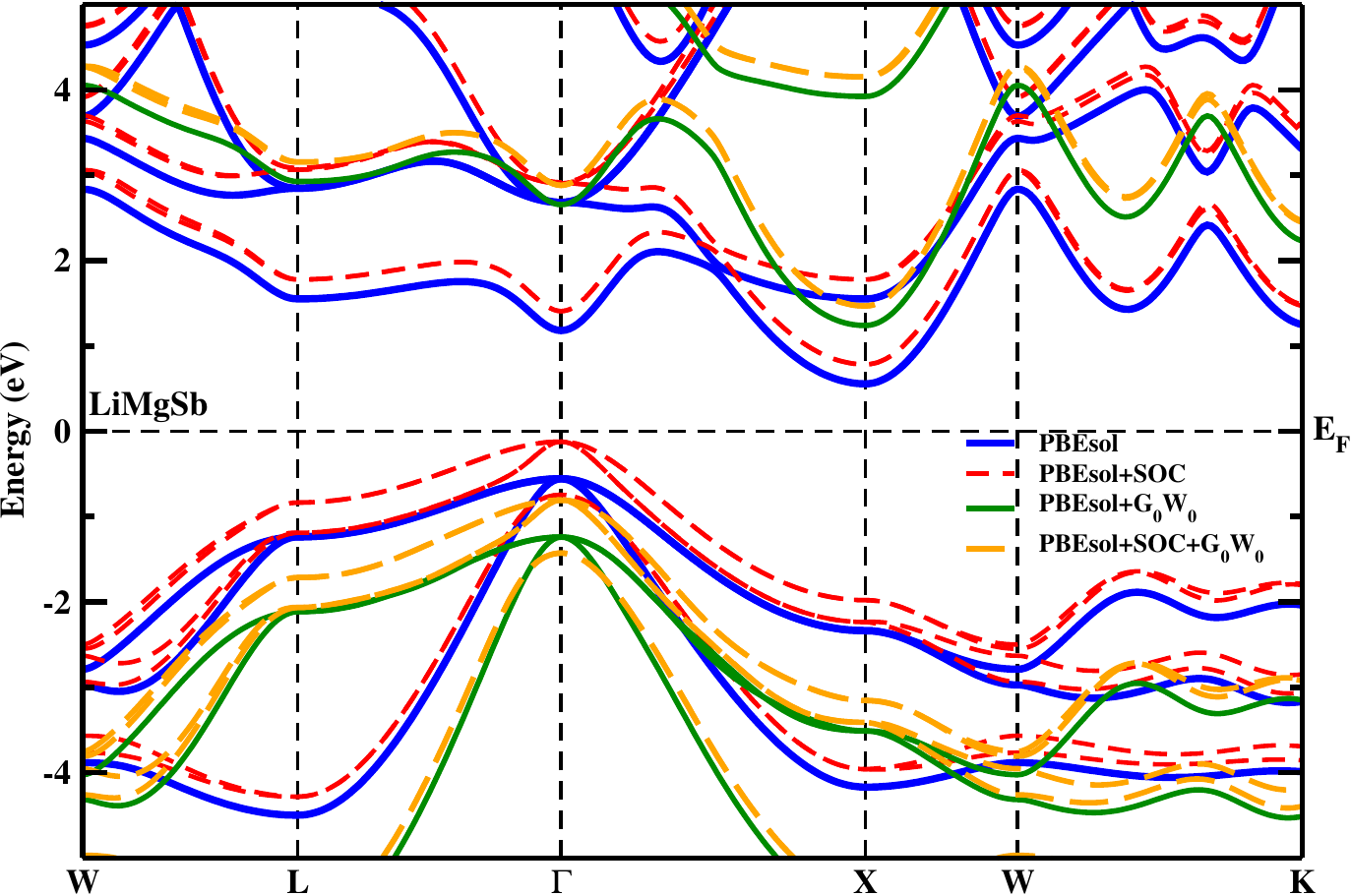}
    
    (b) LiMgSb
\end{minipage}

\caption{
Electronic band structures of the half-Heusler compounds (a) LiZnSb and (b) LiMgSb calculated using PBEsol without SOC (solid blue lines), with SOC (dotted red lines), and quasiparticle-corrected PBEsol+$G_0W_0$ without SOC (solid green lines) and with SOC (dotted orange lines). The Fermi level is shifted to 0~eV and indicated by the horizontal black dotted line. The vertical black dotted lines denote the high-symmetry points along the Brillouin zone path (W--L--$\Gamma$--X--W--K).
}

\label{fig:bands}
\end{figure*}

\subsection{The Quasi-particle Bandgaps}

DFT generally underestimates the band gaps of semiconductors and insulators, a limitation commonly referred to as the ``band-gap problem.'' It is a common misconception in the community that this problem arises from the use of approximate exchange-correlation functionals \cite{dftofbandgap}. However, the problem is more fundamental in nature and is not resolved within the conventional KS formulation of DFT. The KS eigenvalues obtained from DFT do not, in general, correspond to the true QP energies and are therefore insufficient to describe single-particle excitation energies \cite{lstat2,review1}.

In this section, we investigate the QP band gaps obtained using the Green's-function-based single-shot $G_0W_0$ method, in which electron--electron ($e$--$e$) correlation effects are incorporated perturbatively, using the KS eigenvalues and eigenfunctions as the starting point for solving the linearized quasiparticle equation\cite{gw_caudia}. The resulting QP energy eigenvalues provide an improved description of single-particle excitation energies and, consequently, of the band gap. Here, $G_0W_0$ calculations were performed using LDA, PBE, and PBEsol as the starting functionals. The resulting band-gap values are summarized in Table~\ref{tab:bandgap_gw}. The PBEsol-$G_0W_0$ band structures are presented in Fig.~\ref{fig:bands}, while those obtained using LDA and PBE as starting points are provided in Figs.~S2 and S3 of the SM.

\begin{table}[htbp]
\caption{
\label{tab:bandgap_gw}
Band gaps of LiZnSb and LiMgSb calculated using single shot $G_0W_0$ applied on LDA, PBE and PBEsol Kohn-Sham eigenstates. \textsuperscript{*}indirect fundamental bandgap at $\Gamma$-L.}
\begin{ruledtabular}
\begin{tabular}{lcccc}
 & \multicolumn{2}{c}{\textbf{LiZnSb}} & \multicolumn{2}{c}{\textbf{LiMgSb}} \\
%\cline{2-3} \cline{4-5}

& \begin{tabular}{c} Indirect \\ $\Gamma-X$ \end{tabular}
& \begin{tabular}{c} Direct \\ $\Gamma-\Gamma$ \end{tabular}
& \begin{tabular}{c} Indirect \\ $\Gamma-X$ \end{tabular}
& \begin{tabular}{c} Direct \\ $\Gamma-\Gamma$ \end{tabular} \\

 & (eV) & (eV) & (eV) & (eV) \\[2pt]
\hline \\
\vspace{2mm}
LDA+$G_0W_0$         & 2.19 & 3.13 & 2.43 & 4.16 \\[3pt]

LDA+SOC+$G_0W_0$     & 1.97 & 2.89 & 2.22 & 3.95 \\[3pt]

PBE+$G_0W_0$         & 2.43(2.27)\textsuperscript{*} & 2.49 & 2.57 & 3.76\\[3pt]

PBE+SOC+$G_0W_0$     & 2.21(2.05)\textsuperscript{*} & 2.27 & 2.36 & 3.56 \\[3pt]

PBEsol+$G_0W_0$      & 2.28 & 2.88 & 2.48 & 3.89 \\[3pt]

PBEsol+SOC+$G_0W_0$  & 2.07 & 2.66 & 2.28 & 3.69 \\[3pt]
\hline
LDA+mBJ              & 1.30 & 1.89 & 1.64 & 2.76  \\[3pt]
LDA+mBJ+SOC          & 1.09 & 1.68 & 1.44 & 2.56 \\[3pt]
PBE+mBJ              & 1.48 & 1.43  & 1.72 & 2.37 \\[3pt]
PBE+mBJ+SOC          & 1.27 & 1.22 & 1.52 & 2.18 \\[3pt]
PBEsol+mBJ           & 1.38 & 1.64 & 1.69 & 2.52 \\[3pt]
PBEsol+mBJ+SOC       & 1.17 & 1.48 & 1.49 & 2.33 \\
\end{tabular}
\end{ruledtabular}
\end{table}

Our $G_0W_0$ calculations predict an indirect fundamental band gap in LiZnSb for all three starting functionals (Table~\ref{tab:bandgap_gw}). Using the LDA and PBEsol functionals, we obtain fundamental indirect band gaps between the $\Gamma$ and X points, with values of 2.19~eV and 2.28~eV, respectively, which are $\approx 1.4$~eV and $\approx 1.54$~eV higher than their respective DFT fundamental band gaps. For PBE, however, the fundamental indirect band gap occurs between the $\Gamma$ and L points, with a value of 2.27~eV, which is $\approx 1.7$~eV higher than the DFT value. Similarly, for LiMgSb, we obtain $G_0W_0$ band gaps of 2.43~eV, 2.57~eV, and 2.48~eV for the LDA, PBE, and PBEsol starting points, respectively, with all three predicting an indirect gap between the $\Gamma$ and X points. These values are $\approx1.33~eV$, $\approx1.46~eV$ and $\approx1.23~eV$ higher than their respective DFT bandgaps. The inclusion of SOC on $G_0W_0$ further reduces the band gaps in both materials (Table~\ref{tab:bandgap_gw}). This substantial increase in the band-gap magnitudes relative to the corresponding DFT values reflects the effects of electron--electron interactions through the self-energy corrections in the $GW$ formalism~\cite{gw1}.

Next, we performed mBJ calculations, which are known to provide improved band-gap estimates with accuracy comparable to that of computationally expensive hybrid functionals and $GW$ methods~\cite{mbj2}. As shown in Table~\ref{tab:bandgap_gw}, LiZnSb exhibits fundamental band gaps of 1.30~eV (indirect, $\Gamma$--X), 1.48~eV (direct, $\Gamma$--$\Gamma$), and 1.38~eV (indirect, $\Gamma$--X) for the LDA-, PBE-, and PBEsol-optimized structures, respectively. The corresponding DFT gaps underestimate these values by 0.49~eV ($\approx38\%$), 0.87~eV ($\approx60\%$), and 0.63~eV ($\approx45\%$), respectively. Although the mBJ potential is independent of the starting exchange--correlation functional, the resulting band gaps differ due to variations in the optimized lattice constants. This is confirmed by calculations performed at a common lattice constant, which yield identical band gaps for all three starting functionals. The PBE result is close to the previously reported value of 1.41~eV~\cite{6}. Similarly, for LiMgSb, we obtain indirect ($\Gamma$--X) band gaps of 1.64~eV, 1.72~eV, and 1.69~eV for the LDA-, PBE-, and PBEsol-optimized structures, respectively. These values exceed the corresponding DFT gaps by 0.54~eV ($\approx32\%$), 0.49~eV ($\approx28\%$), and 0.58~eV ($\approx34\%$), respectively. The PBE result again agrees closely with the reported value of 1.75~eV~\cite{5}. Although the mBJ approach is applicable to a wide range of materials, it underestimates the $G_0W_0$ band gaps of both LiZnSb and LiMgSb by approximately 0.8--0.9~eV ($\approx35$--$40\%$). Furthermore, the mBJ approach does not resolve the inconsistency in the predicted band-gap nature of LiZnSb.

Similar to our analysis of the DFT band gaps, we performed $G_0W_0$ cross-calculations using different starting functionals and optimized lattice constants to examine their respective effects on the quasiparticle band gaps of both compounds. To investigate the functional dependence, we first performed calculations using the PBEsol-optimized lattice constants for all three starting functionals. For LiZnSb, the band gap decreases by $\approx 1.1\%$ for LDA and increases by $\approx 2.63\%$ for PBE relative to PBEsol. Similarly, for LiMgSb, the band gap decreases by $\approx 0.39\%$ for LDA and increases by $\approx 2.64\%$ for PBE. Next, to examine the effect of lattice constants, we performed calculations using the PBEsol functional at the lattice constants optimized using LDA, PBEsol, and PBE. Taking the PBEsol lattice constant as a reference, we find that, for LiZnSb, the LDA lattice constant ($\approx 1.32\%$ smaller than the PBEsol value) reduces the band gap by $\approx 39.59\%$, whereas the PBE lattice constant ($\approx 0.33\%$ larger than the PBEsol value) reduces it by $\approx 2.42\%$. In contrast, for LiMgSb, the band gap decreases by $\approx 1.79\%$ and increases by $\approx 1.04\%$ using the LDA ($\approx 1.38\%$ smaller) and PBE ($\approx 0.94\%$ larger) lattice constants, respectively. Comparing these changes with the corresponding DFT results discussed in the previous section, we find that the \(G_0W_0\) calculations resolve the inconsistency in the predicted band-gap nature of LiZnSb, although the dependence of the band gap on the lattice constant persists. This highlights the importance of using consistent lattice parameters in electronic-structure calculations, as employing lattice constants optimized with one functional in subsequent calculations using a different functional may lead to substantial changes in the predicted properties.

\begin{table*}[htbp]
\caption{
Quasiparticle energy shifts, $\Delta E=E_{\mathrm{QP}}-E_{\mathrm{DFT}}$,
at the conduction-band minima at the L, $\Gamma$, and X points
in $\mathrm{LiZnSb}$ and $\mathrm{LiMgSb}$.
}
\label{tab:qp_shifts}
\begin{ruledtabular}
\begin{tabular}{lcccccc}
& \multicolumn{3}{c}{$\mathrm{LiZnSb}$} & \multicolumn{3}{c}{$\mathrm{LiMgSb}$} \\
\cline{2-4} \cline{5-7}
Method &
$\Delta E_{L_c}$ (eV) &
$\Delta E_{\Gamma_c}$ (eV) &
$\Delta E_{X_c}$ (eV) &
$\Delta E_{L_c}$ (eV) &
$\Delta E_{\Gamma_c}$ (eV) &
$\Delta E_{X_c}$ (eV) \\
\hline
LDA        & 0.97 & 1.60 & 0.70 & 1.47 & 1.62 & 0.67 \\
LDA+SOC    & 1.26 & 1.89 & 1.00 & 1.47 & 1.62 & 0.67 \\
PBE        & 0.61 & 1.08 & 0.54 & 1.34 & 1.42 & 0.67 \\
PBE+SOC    & 0.71 & 1.08 & 0.54 & 1.34 & 1.42 & 0.67 \\
PBEsol     & 0.76 & 1.62 & 0.30 & 1.38 & 1.48 & 0.68 \\
PBEsol+SOC & 1.14 & 1.69 & 0.99 & 1.38 & 1.48 & 0.69 \\
\end{tabular}
\end{ruledtabular}
\end{table*}

Next, it is important to understand why LiZnSb exhibits a direct band gap for PBE and PBEsol (or an indirect gap for LDA) at the DFT level, but an indirect band gap in all the $G_0W_0$ calculations, despite the latter starting from the DFT eigenvalues. To investigate this, we analyzed the lowest-lying quasiparticle (QP) band energies at the $\Gamma$, X, and L points and calculated their shifts relative to the corresponding DFT energies, as summarized in Table~\ref{tab:qp_shifts}. In both compounds, the $\Gamma$ point exhibits the largest upward shift, followed by the L and X points. For LiZnSb, the energy differences among these three conduction-band minima are relatively small at the DFT level. While the X-point minimum lies below that at L for LDA and PBEsol, the opposite is true for PBE. However, the larger upward QP correction at L compared to X reverses their relative ordering, resulting in an indirect fundamental band gap between $\Gamma$ and X for LDA and PBEsol and between $\Gamma$ and L for PBE.

To understand the origin of these non-uniform QP corrections, we further examined the individual self-energy contributions, as shown in Table~\ref{tab:self_energy_components}. The major differences arise from the exchange-energy contribution in $G_0W_0$ and the exchange-correlation potential, $V_{XC}$, at the DFT level, at the three points. We calculated the quantity $\Delta S= \Sigma_X+\mathrm{Re}\Sigma_C - V_{XC}$, which is 2.99~eV at the L point, 3.53~eV at the $\Gamma$ point, and 2.72~eV at the X point for LiZnSb using PBEsol. For LiMgSb, we obtained $\Delta S=3.26$~eV at the L and $\Gamma$ points, whereas it is 2.17~eV at the X point. Although the exact magnitudes of the QP corrections depend on all components of the self-energy, this analysis provides a qualitative understanding of the observed trends. The larger the difference between the treatments of exchange at the DFT and $G_0W_0$ levels, the larger the QP correction. Furthermore, the magnitude of $\Sigma_X$ at X and L is approximately 34\% and 10.5\% lower, respectively, than that at $\Gamma$. The corresponding decreases for LiMgSb are approximately 37\% and 11\%, respectively. 

\begin{figure*}[htbp]
    \centering
    \includegraphics[width=0.8\textwidth]{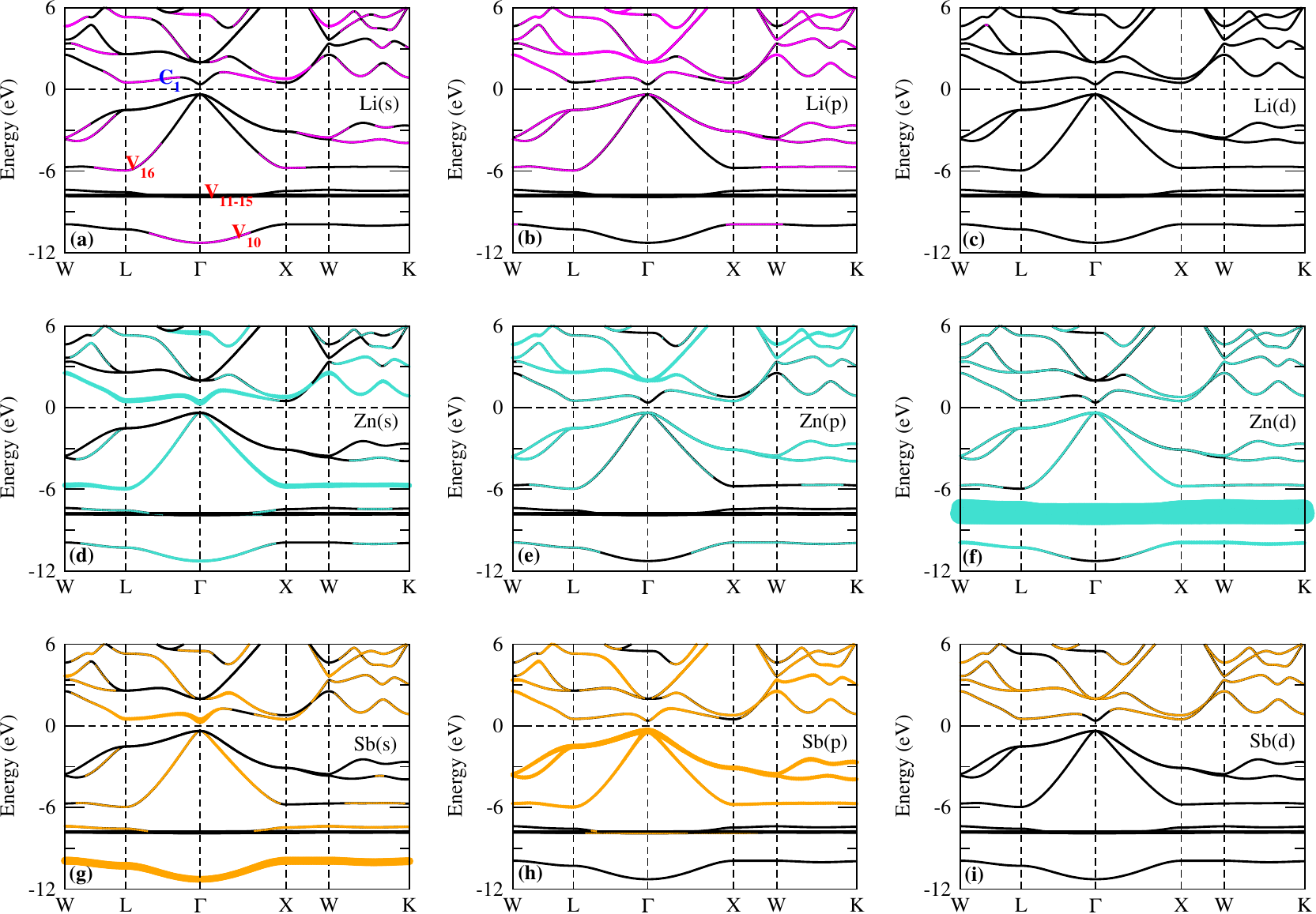}
    \caption{Orbital projected band structures for LiZnSb showing the contributions from Li, Zn, and Sb atomic orbitals. The circle size represents the magnitude of the orbital contribution.}
    \label{fig:ocz}
\end{figure*}

\begin{figure*}[htbp]
    \centering
    \includegraphics[width=0.8\textwidth]{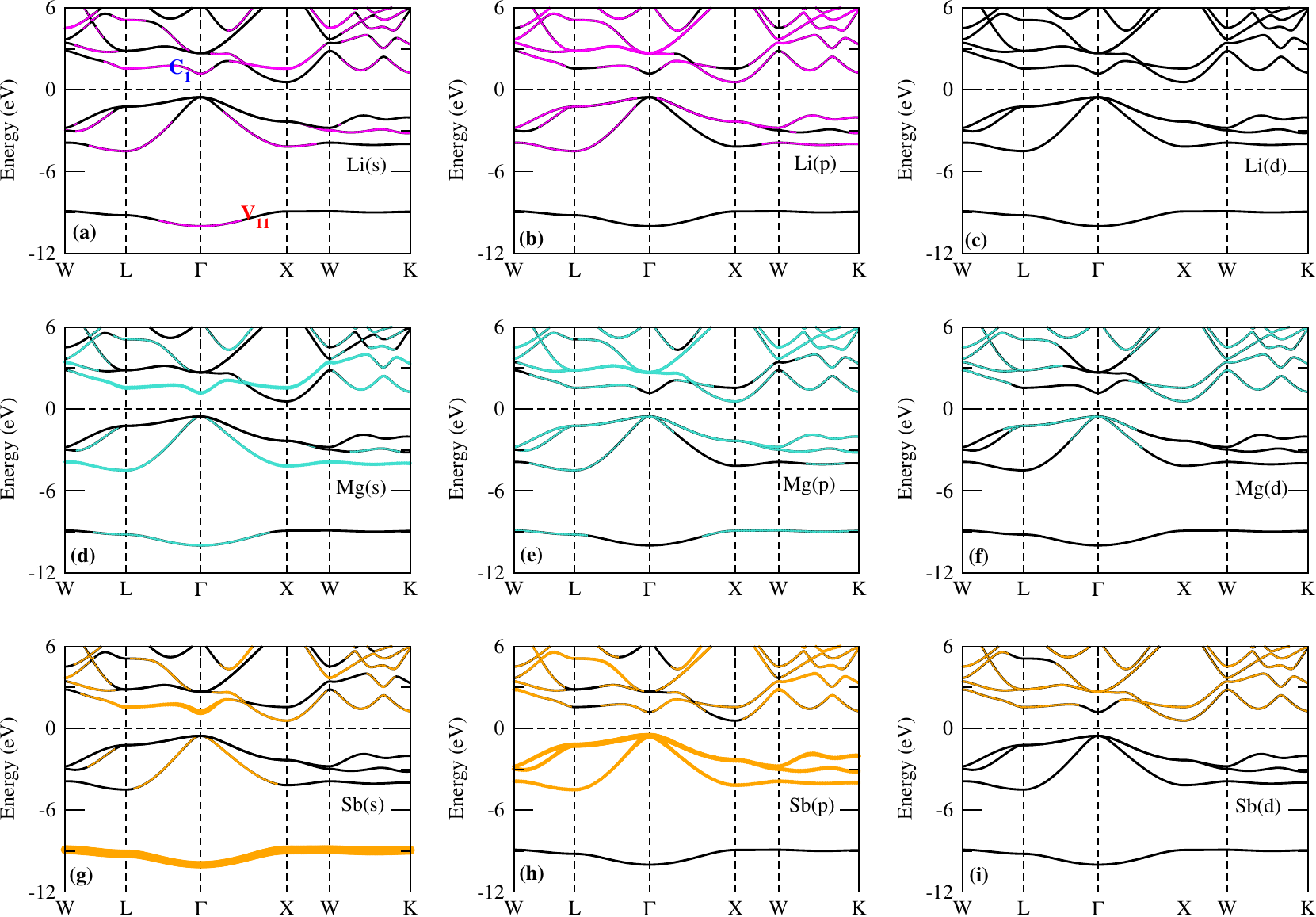}
    \caption{Orbital projected band structures for LiMgSb showing the contributions from Li, Mg, and Sb atomic orbitals. The circle size represents the magnitude of the orbital contribution.}
    \label{fig:ocm}
\end{figure*}

By analyzing the orbital-resolved band structures of LiZnSb (Fig.~\ref{fig:ocz}) and LiMgSb (Fig.~\ref{fig:ocm}), we found that these differences are related to the $s$-orbital contributions at these points. For instance, in LiZnSb, the $\Gamma_{c_1}$ state consists entirely of $s$-orbital contributions from Li, Zn, and Sb, with Zn($s$) contributing the most and Li($s$) the least. In contrast, $X_{c_1}$ has contributions from Li($p,d$), Zn($p,d$), and Sb($s,d$) states, while $L_{c_1}$ receives contributions from all three orbital channels ($s,p,d$) of Li, Zn, and Sb, with the $s$ character being dominant. The total $s$-orbital character decreases from $100\%$ at $\Gamma$ to $68\%$ at L and $23\%$ at X. This variation in the $s$-orbital character correlates with the differences in the exchange self-energy and, consequently, the QP corrections. A similar dependence of the self-energy on the orbital character of electronic states has also been reported for Cu in Ref.~\cite{strocov2002band}, where states with a large $s$-orbital character exhibit anomalous QP shifts. A similar explanation also applies to LiMgSb, where the $\Gamma_{c_1}$ state receives contributions from Li($s$), Mg($s$), and Sb($s$), whereas $X_{c_1}$ has contributions from Li($p$), Mg($p,d$), and Sb($s,d$). At $L_{c_1}$, contributions arise from the $s$, $p$, and $d$ orbitals of all three constituent atoms. The corresponding quasiparticle shifts are consistent with the above interpretation. However, unlike LiZnSb, LiMgSb retains its indirect band-gap nature because of the larger energy separation between the conduction-band minima at the L, $\Gamma$, and X points, as discussed earlier.

\begin{table*}[ht]
\centering
\caption{Exchange and correlation self-energy contributions at selected
high-symmetry points for LiZnSb and LiMgSb. All values are in eV.}
\label{tab:self_energy_components}
\begin{ruledtabular}
\begin{tabular}{lcccccc}
 & \multicolumn{3}{c}{LiZnSb} 
 & \multicolumn{3}{c}{LiMgSb} \\
\cline{2-4}\cline{5-7}
 & $\mathrm{L}_{c_1}$ & $\Gamma_{c_1}$ & $\mathrm{X}_{c_1}$
 & $\mathrm{L}_{c_1}$ & $\Gamma_{c_1}$ & $\mathrm{X}_{c_1}$ \\
\hline
$\Sigma_{x}$ 
& -9.25 & -10.34 & -6.80 & -6.53 & -7.35 & -4.63 \\

$\mathrm{Re}\,\Sigma_{c}$ 
& -1.09 & -0.82 & -0.82 & -0.82 & -0.82 & -1.09 \\

$\mathrm{Im}\,\Sigma_{c}$ 
& -0.016 & -0.014 & -0.008 & -0.016 & -0.022 & -0.022 \\

$V_{\mathrm{xc}}$ 
& -13.33 & -14.69 & -10.34 & -10.61 & -11.43 & -7.89 \\
\end{tabular}
\end{ruledtabular}
\end{table*}

A more detailed analysis of the $G_0W_0$ output in \textsc{exciting}\cite{exe} shows that the valence bands (VBs) \(V_{{10-15}}\) [Fig.~\ref{fig:ocz}(a)] in LiZnSb and \(V_{{11}}\) [Fig.~\ref{fig:ocz}(b)] in LiMgSb exhibit lower values of the QP renormalization factor, $Z_{n\mathbf{k}}$, given by\cite{mot1, review1,imada1998metal}
\[
Z_{n\mathbf{k}} =
\left[
1 -
\left.
\frac{\partial \operatorname{Re}\Sigma_{C,n\mathbf{k}}(\omega)}
{\partial \omega}
\right|_{\omega=E_{n\mathbf{k}}^{\mathrm{QP}}}
\right]^{-1}.
\]
The parameter $Z_{n\mathbf{k}}$ measures the spectral weight carried by the QP peak. A value of $Z_{n\mathbf{k}}\approx 1$ indicates that a large fraction of the spectral weight is concentrated in the QP peak and that the QP can be more closely described by a one-electron state\cite{mot1,review1}. To obtain $Z_{n\mathbf{k}}$, we must examine how $\operatorname{Re}(\Sigma_C)$ varies with frequency ($\omega$)\cite{review1}. The more negative the slope, the smaller the value of $Z_{n\mathbf{k}}$ and, consequently, the lower the QP spectral weight. At the $\Gamma$ point, the bands \(V_{{11-15}}\) in LiZnSb exhibit $Z_{n\mathbf{k}}\approx 0.6$, compared with values of 0.8–0.98 for the remaining occupied bands. For these bands, $\operatorname{Re}(\Sigma_C)\approx 5.4$~eV, which is higher than the corresponding values (0.9–3~eV) for the other occupied states. Furthermore, the orbital-resolved band structure reveals that these bands have dominant contributions from Zn(3d) electrons (Fig.~\ref{fig:ocz}). The low values of $Z_{n\mathbf{k}}$ and high values of $\operatorname{Re}(\Sigma_C)$ indicate a substantial correlation self-energy contribution associated with the Zn(3d) electrons in LiZnSb. The VB \(V_{{10}}\) also exhibits $Z_{n\mathbf{k}}=0.65$ and $\operatorname{Re}(\Sigma_C)=4.35$~eV and is dominated by Sb(5s) electrons. This suggests that Sb(5s) electrons also have a larger correlation contribution than those associated with the other bands, although it is smaller than that observed for \(V_{{11-15}}\). We also analyzed $\operatorname{Im}(\Sigma_C)$, which is associated with the lifetime of a QP. A larger magnitude of $\operatorname{Im}(\Sigma_C)$ corresponds to a shorter-lived excitation. For \(V_{{10}}\), $\operatorname{Im}(\Sigma_C)=2.31$~eV, which is larger than the corresponding values (0.01–0.2~eV) for the remaining occupied bands. A similar analysis of LiMgSb reveals that, in the absence of d electrons, the behaviour observed for \(V_{11-15}\) in LiZnSb is not reproduced. However, the VB \(V_{{11}}\) in LiMgSb exhibits the smallest value of $Z_{n\mathbf{k}}$ (0.22), which is significantly lower than the corresponding values (0.79–0.99) for the other occupied states. For this band, $\operatorname{Re}(\Sigma_C)$ and $\operatorname{Im}(\Sigma_C)$ are 5.44~eV and 2.99~eV, respectively, and the band is dominated by Sb(5s) electrons (Fig.~\ref{fig:ocm}). These observations indicate that the Sb(5s)-dominated states exhibit a substantial correlation self-energy contribution, accompanied by reduced QP spectral weight and enhanced damping. However, a relatively small value of $Z_{n\mathbf{k}}$ does not necessarily imply strong electronic correlations, since such values can also occur in weakly correlated systems\cite{review1}.

The above analysis highlights the challenges in accurately predicting band gaps. Different levels of theory, approximations, and computational parameters can yield substantially different results, raising the question of which theoretical predictions should be trusted. Conventionally, theoretical band gaps are benchmarked against experimentally determined band-gap values. Experimentally, band gaps are commonly determined using direct spectroscopic techniques or indirectly through transport and optical measurements. Photoemission and inverse photoemission spectroscopies probe the occupied and unoccupied electronic states, respectively, and the energy difference between the CBM and VBM provides an estimate of the quasiparticle gap, which is closely related to the many-body $GW$ description~\cite{mot1,mot2,mot3,mot4,mot5}. In contrast, indirect methods are based on estimating the band gap from experimentally measured transport and optical quantities~\cite{methods}. If one considers the fundamental definitions, a direct comparison between a QP band gap and a gap estimated using one of these indirect methods should be avoided, as such estimates are based on processes that may involve electron excitations within the material, whereas the QP band gap is associated with electron addition and removal, as described in the previous section. Consequently, such a comparison does not necessarily involve the same physical quantities. Moreover, the challenges associated with these techniques arise at two levels: first, the process of obtaining these quantities, i.e., data collection, and second, the estimation of the band gap from these quantities through fitting.

The problem is even more complex for indirect-band-gap materials, where phonon-assisted transitions have lower probabilities than corresponding direct optical transitions. For instance, optical measurements of reflectance and transmittance, even under ideal measurement conditions, strongly depend on the thickness of the sample~\cite{tauc}, as variations in thickness may lead to different results due to differences in optical path length and interference effects~\cite{tauc,methods1}. Moreover, using either reflectance or transmittance measurements alone is insufficient for accurate band-gap prediction. Determining the absorption coefficient from transmittance and reflectance measurements or using the Kubelka--Munk function as an equivalent absorption-related quantity in Tauc analysis~\cite{tauc} would be a better approach~\cite{methods}. However, approximations~\cite{tauc} involved in both processes may compromise the conclusions. Further, at the second level, fitting the data by plotting a Tauc plot is also ambiguous, as it may be affected by structural disorders, thermal fluctuations, or defects, leading to tail states that contribute to Urbach tails~\cite{urbach1,urbach2}. Ignoring these sub-gap contributions may lead to an underestimation of the true band-gap energy\cite{methods}. Even if all such effects are taken care of and assuming that the Tauc plot is ideally perfect, the selection of the energy range chosen for linear fitting is largely at the researcher's discretion~\cite{methods1}.

Despite these limitations, indirect methods remain widely used because of their relative simplicity and shorter measurement times, whereas direct spectroscopic techniques are often expensive and require specialized experimental conditions~\cite{methods2}. For LiMgSb, Andreea Beleanu et al.~\cite{2} reported a direct band gap of 0.9~eV, which has been compared directly with the indirect band gaps obtained from DFT calculations in the literature~\cite{5,3,9,10,11}. The limitations discussed above raise concerns regarding the validity of such comparisons. Moreover, the development of new theoretical and computational methods is generally benchmarked~\cite{bench1,bench2,bench3} against data available in databases such as those in Refs.~\cite{bench4,bench5}, which predominantly comprise band-gap values derived from experimental measurements using these fitting procedures. This raises a fundamental question: to what extent can these fitting procedures accurately determine the band gap when applied to ideal data free from experimental uncertainties? Addressing this question is important not only for identifying the intrinsic limitations of these fitting procedures but also for understanding the pitfalls of directly comparing DFT-calculated band gaps with those estimated using such techniques. In the following sections, we investigate this issue using optical absorption and transport properties.

%******************** Optical Properties***************

\subsection{\label{sec:level2}Tauc Analysis of Theoretically Calculated Absorption Coefficients}

In this section, we examine the reliability of estimating band gaps using the Tauc method. For this purpose, we use theoretically calculated absorption coefficients, $\alpha$, and apply the Tauc method to them~\cite{opt,tauc}. The absorption coefficients of LiZnSb and LiMgSb (Fig.~S13 of the SM) are calculated within the independent-particle approximation (IPA) using three different electronic structures: (i) KS eigenvalues and wavefunctions obtained from DFT, (ii) DFT eigenstates with a scissor correction corresponding to the difference between the DFT and $G_0W_0$ gaps, and (iii) quasiparticle energies obtained directly from single-shot $G_0W_0$ calculations. The calculation of $\alpha$ uses information about the corresponding DFT or $G_0W_0$ band gaps\cite{exe}; therefore, it will be interesting to see whether the Tauc method can reproduce these band-gap values. Moreover, since these calculations are performed on materials with no impurities, defects, or disorder, we can say that the problems associated with data generation have been avoided. Further, although the accuracy of the optical absorption spectra obtained within IPA is subject to limitations~\cite{review1}, assessing their accuracy is not the objective here. To put it briefly, this provides an ideal way to test this method, and it is therefore interesting to examine how closely the values estimated from the Tauc analysis reproduce the corresponding DFT and $G_0W_0$ band gaps for these compounds. For $\mathrm{LiMgSb}$, this comparison is particularly interesting, as Andreea Beleanu \textit{et al.}~\cite{2} reported a direct band gap of 0.9~eV obtained using Tauc analysis.

\begin{figure}[htbp]
    \centering
    \includegraphics[width=1.0\linewidth]{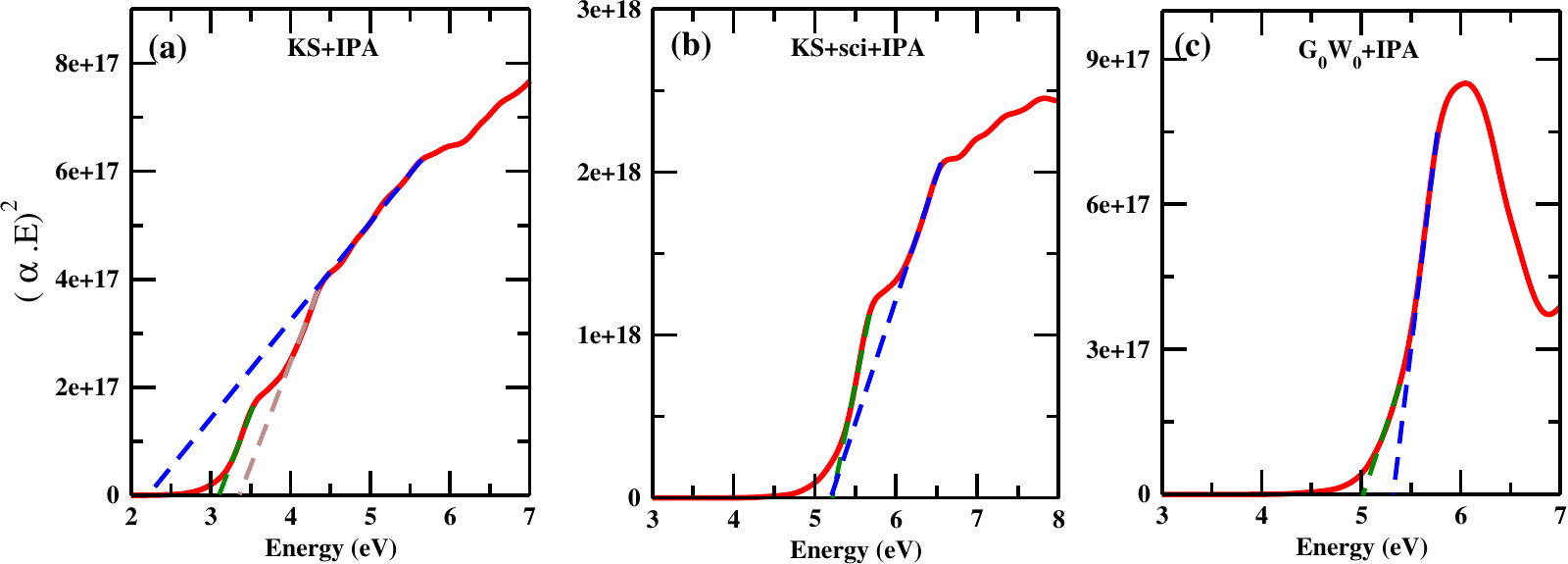}
    \caption{Tauc plot used to determine the optical band gap of LiMgSb. The linear fit to the absorption edge is extrapolated to $(\alpha E)^2 = 0$ to estimate the direct optical band gap.}
    \label{fig:tauc_mg_dir}
\end{figure}

First, we analyze LiMgSb under the assumption of a direct allowed transition. The quantity $(\alpha E)^2$ is calculated and plotted as a function of photon energy ($E$) for the three cases, as shown in Fig.~\ref{fig:tauc_mg_dir}. The linear regions of these curves near the edge are then identified and extrapolated to $(\alpha E)^2=0$, as indicated by the green, brown, and blue dotted lines. For the KS--IPA spectrum (Fig.~\ref{fig:tauc_mg_dir}(a)), three linear regions are identified and, upon fitting, yield band-gap values of 3.13~eV, 3.37~eV, and 2.21~eV, which overestimate the fundamental band gap by more than 1~eV. Similarly, values of 5.21~eV and 5.20~eV are obtained for the scissor-corrected KS spectrum (Fig.~\ref{fig:tauc_mg_dir}(b)), while values of 5.01~eV and 5.32~eV are obtained for the $G_0W_0$ spectrum (Fig.~\ref{fig:tauc_mg_dir}(c)). These values overestimate the fundamental band gap by $>2.5$~eV and the minimum direct band gap by $>1$~eV (Tables~\ref{tab:bandgap_dft} and~\ref{tab:bandgap_gw}). Our results demonstrate that the estimated gap depends strongly on the choice of linear fitting region. In particular, fitting a region at higher photon energies can yield a smaller extrapolated gap, depending on the slope of the fitted line, as observed for the KS--IPA spectrum (Fig.~\ref{fig:tauc_mg_dir}(a)).

\begin{figure}[htbp]
    \centering
    \includegraphics[width=\linewidth]{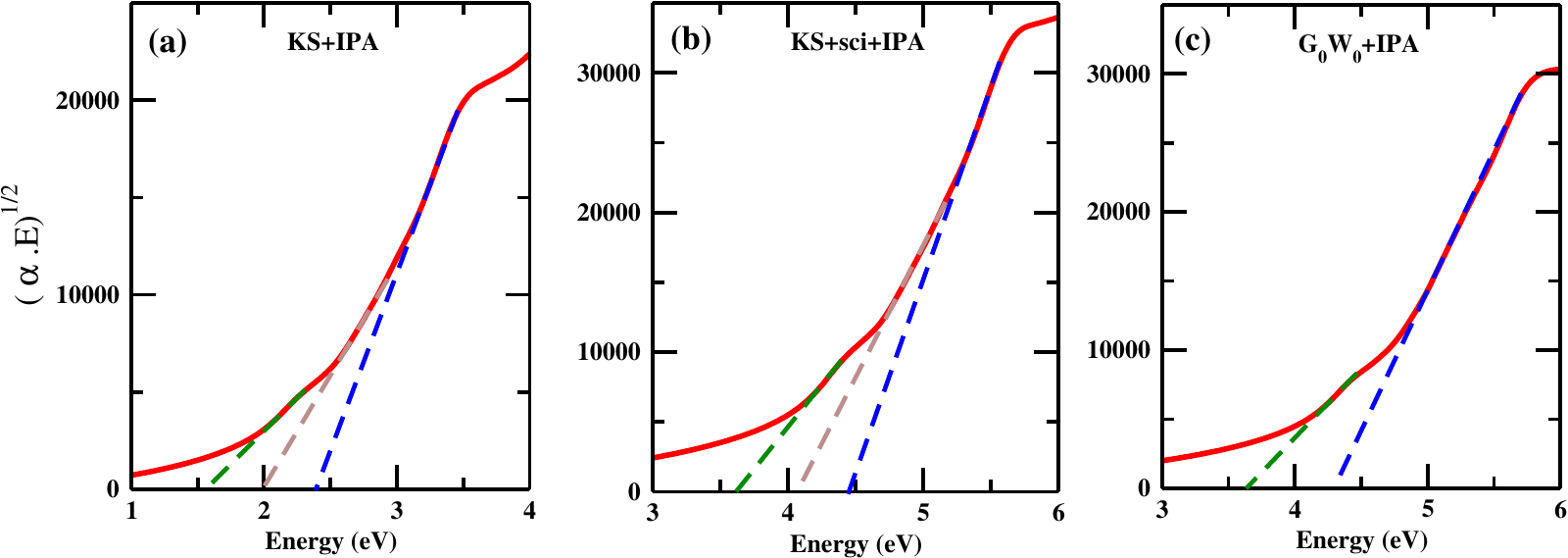}
    \caption{Tauc plots used to determine the indirect optical band gap of LiMgSb. The quantity $(\alpha E)^{1/2}$ is plotted as a function of photon energy, and the linear region near the absorption edge is extrapolated to $(\alpha E)^{1/2}=0$ to estimate the indirect band gap.}
    \label{fig:tauc_mg_ind}
\end{figure}

Next, we perform Tauc analysis appropriate for indirect-gap materials in LiMgSb. For this purpose, the quantity $(\alpha E)^{1/2}$ is calculated and plotted as a function of photon energy ($E$). The linear regions near the absorption edge are extrapolated to $(\alpha E)^{1/2}=0$ to estimate the optical band gap, as shown in Fig.~\ref{fig:tauc_mg_ind}. For the KS--IPA spectrum (Fig.~\ref{fig:tauc_mg_ind}(a)), the estimated values are 1.57~eV, 1.98~eV, and 2.38~eV, which overestimate the fundamental band gap by $\approx~0.5$~eV. The lowest estimate of 1.57~eV, however, underestimates the corresponding direct band gap of 1.74~eV by 0.17~eV. For the scissor-corrected KS spectrum (Fig.~\ref{fig:tauc_mg_ind}(b)), the estimated band gaps are 3.63~eV, 4.07~eV, and 4.45~eV. Finally, for the $G_0W_0$ spectrum (Fig.~\ref{fig:tauc_mg_ind}(c)), the estimated values are 3.63~eV and 4.29~eV, both of which overestimate the corresponding $G_0W_0$ fundamental band gap by $>1$~eV. Overall, the values obtained using the indirect-transition assumption are consistently smaller than those obtained using the direct-transition assumption for the same spectra.

\begin{figure}[htbp]
    \centering
    \includegraphics[width=\linewidth]{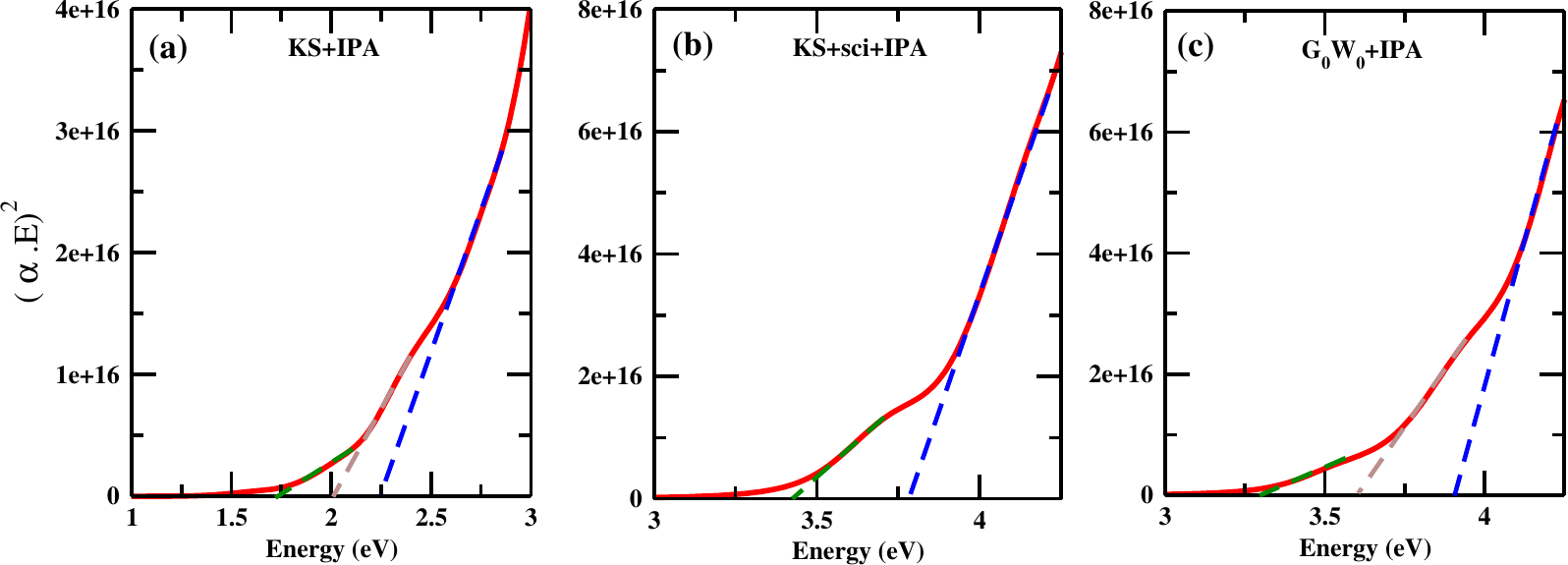}
    \caption{Tauc plot used to determine the optical band gap of LiZnSb. The linear fit to the absorption edge is extrapolated to $(\alpha E)^2 = 0$ to estimate the direct optical band gap.}
    \label{fig:tauc_zn_dir}
\end{figure}

Motivated by the results for $\mathrm{LiMgSb}$, we perform an analogous Tauc analysis of the absorption spectrum of $\mathrm{LiZnSb}$. First, to analyse direct transitions, the quantity $(\alpha E)^2$ is plotted as a function of photon energy ($E$), as shown in Fig.~\ref{fig:tauc_zn_dir}. Upon linear fitting and extrapolation, the estimated band gaps for the KS spectrum (Fig.~\ref{fig:tauc_zn_dir}(a)) are 1.73~eV, 2.01~eV, and 2.24~eV, all of which overestimate the corresponding DFT band gap by $\geq 1$~eV. For the scissor-corrected KS spectrum (Fig.~\ref{fig:tauc_zn_dir}(b)), the estimated values are 3.43~eV and 3.78~eV. Similarly, the $G_0W_0$ spectrum (Fig.~\ref{fig:tauc_zn_dir}(c)) yields band-gap estimates of 3.29~eV, 3.60~eV, and 3.90~eV, all of which exceed the $G_0W_0$ fundamental band gap by $\geq 1$~eV. The lowest estimate of 3.29~eV exceeds the minimum direct band gap by only 0.4~eV.

\begin{figure}[htbp]
    \centering
    \includegraphics[width=\linewidth]{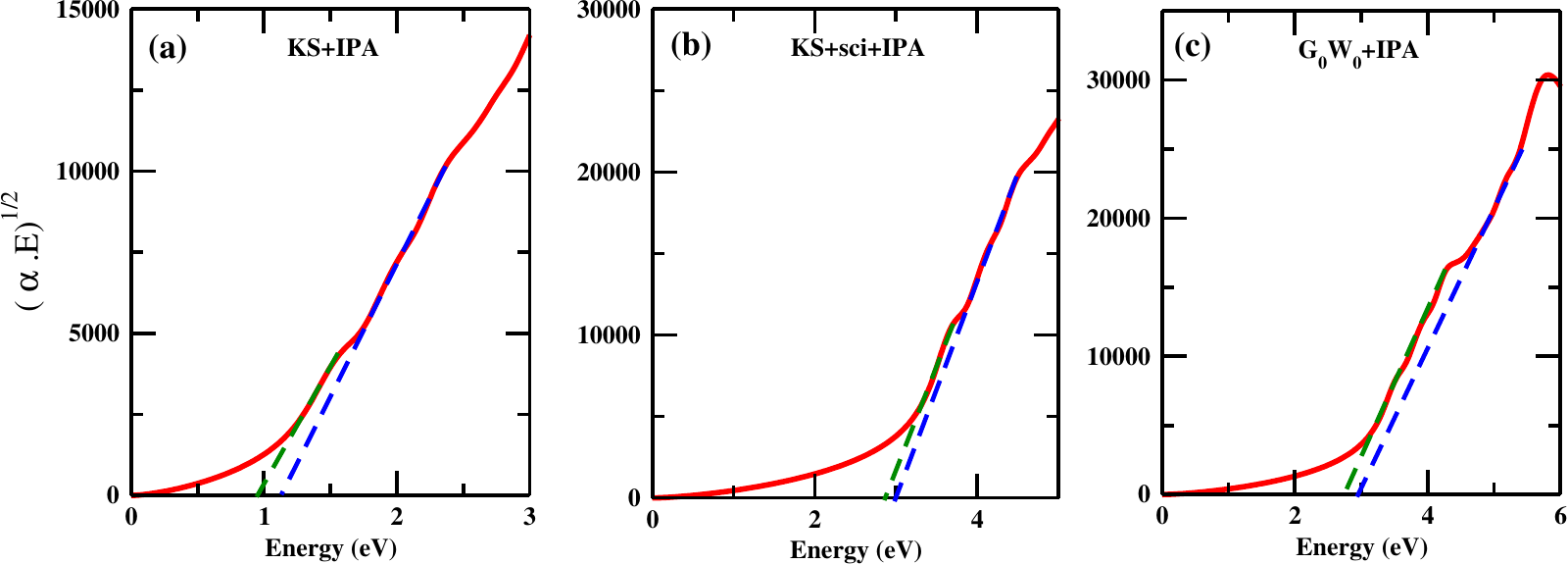}
    \caption{Tauc plot used to determine the optical band gap of LiZnSb. The linear fit to the absorption edge is extrapolated to $(\alpha E)^{1/2} = 0$ to estimate the indirect band gap.}
    \label{fig:tauc_zn_ind}
\end{figure}

Lastly, we perform an indirect-transition Tauc analysis for $\mathrm{LiZnSb}$ by calculating $(\alpha E)^{1/2}$ and fitting two linear regions, as shown in Fig.~\ref{fig:tauc_zn_ind}. For the KS spectrum (Fig.~\ref{fig:tauc_zn_ind}(a)), the estimated band gaps are 0.96~eV and 1.14~eV, with an overestimation of $\geq 0.2$~eV. For the scissor-corrected KS spectrum (Fig.~\ref{fig:tauc_zn_ind}(b)), the corresponding values are 2.89~eV and 2.99~eV. Both estimates overestimate the indirect band gap obtained from the $G_0W_0$ calculations. However, the lower estimate of 2.89~eV is very close to the direct band gap of 2.88~eV (Table~\ref{tab:bandgap_gw}). Finally, for the $G_0W_0$ spectrum (Fig.~\ref{fig:tauc_zn_ind}(c)), the estimated band gaps are 2.74~eV and 2.95~eV, both of which overestimate the fundamental indirect band gap obtained from the $G_0W_0$ calculations by $\geq 0.46$~eV; however, they are closer to the minimum direct gap of 2.88~eV.

The above analysis provides interesting insights. The estimated band-gap value depends strongly on the slope of the selected linear region, the assumed transition type, and the fitting parameters. For the same absorption spectrum, the band gaps estimated under the assumption of direct transitions are higher than those obtained under the assumption of indirect transitions. The differences range from 0.54 to 0.57~eV for LiZnSb and from 0.64 to 1.57~eV for LiMgSb. Moreover, the final estimates depend strongly on the choice of the linear fitting region, which is largely at the researcher's discretion. Based on our results, the Tauc method overestimates the fundamental band gap by 14--90\%, with the estimated gap reaching nearly twice the fundamental gap, as observed for LiMgSb in case (iii). Hence, we conclude that the Tauc method is not a reliable method for estimating the true band gap of a material.

\begin{figure}[htbp]
    \centering
    \includegraphics[width=\linewidth]{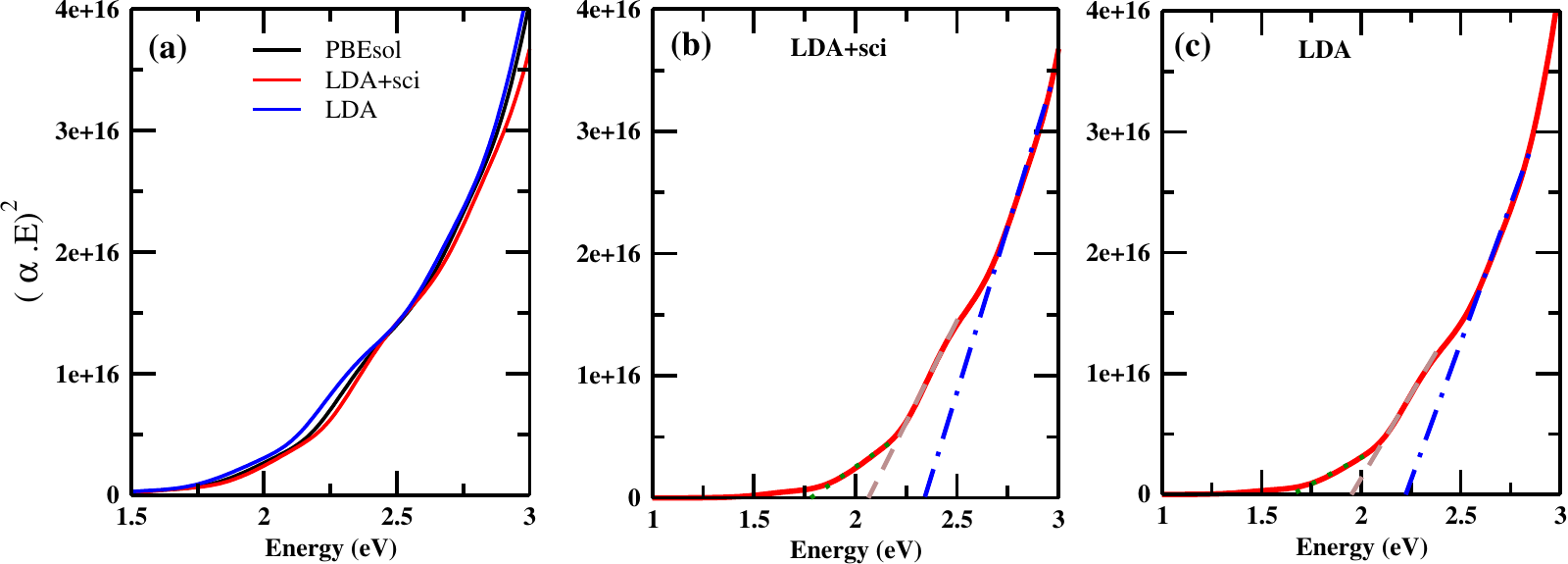}
    \caption{Tauc plots for LiZnSb using different dispersion features. (a) Comparison of $(\alpha E)^2$ obtained using PBEsol (black), LDA (blue), and scissor-corrected LDA (red) dispersions. (b) Tauc analysis using scissor-corrected LDA dispersions at the PBEsol lattice constant. (c) Tauc analysis using LDA dispersions at the PBEsol-optimized lattice constant.}
    \label{fig:features}
\end{figure}

So far, we have focused only on the estimated band-gap values; however, optical transitions are also influenced by the features of the electronic dispersions near the band gap\cite{ashcroft1976solid}. Such variations are generally overlooked in experimental analyses. However, we argue that they can influence the slope of the Tauc plot and, consequently, the estimated band gaps. For instance, in strongly correlated electron systems (Mott insulators)\cite{mott}, the band gap may remain relatively unchanged with temperature, while the electronic dispersions can undergo considerable changes. Therefore, it would be interesting to investigate a system in which the fundamental band gap remains unchanged but the electronic dispersions exhibit slight variations, and examine how these variations influence the band gaps estimated using the Tauc method. For this purpose, we choose LiZnSb, which exhibits relatively small changes in the band-gap value and retains its band-gap nature at the DFT level (Table~\ref{table1}). We also calculate its electronic band structure using the LDA functional at the PBEsol-optimized lattice constant, obtaining a direct band gap of 0.63~eV ($\Gamma-\Gamma$), which is 0.12~eV lower than that obtained using the PBEsol functional. The two band gaps can be brought into agreement by applying a scissor correction of 0.12~eV to the LDA band structure, as shown in Fig.~S14 of the SM. Furthermore, the dispersion features obtained using the two functionals exhibit only minor differences. The occupied bands are nearly identical, with barely noticeable differences in their curvature, whereas slight differences are more apparent in the unoccupied bands. These differences arise solely from the choice of exchange-correlation functional, as all other computational parameters are kept identical.

Next, we calculate the absorption coefficient for the scissor-corrected LDA dispersions and obtain the corresponding Tauc quantity for direct transitions, as shown in Fig.~\ref{fig:features}(a). The resulting curves exhibit different slopes, which are expected to influence the estimated band gaps. We then identify three linear regions corresponding to those selected previously for the direct-transition Tauc analysis of LiZnSb using the PBEsol functional. Following the same fitting procedure over identical energy ranges, we obtain band-gap estimates of 1.79~eV, 2.06~eV, and 2.35~eV, as shown in Fig.~\ref{fig:features}(b). These values are higher than the corresponding PBEsol estimates by 50--110~meV. This shows that the Tauc estimates are also sensitive to changes in the electronic dispersion features, which may arise from variations in experimental conditions, such as temperature. To verify that the scissor correction does not introduce additional changes in the Tauc analysis beyond shifting the band gap, we also perform the analysis using $\alpha$ calculated with the LDA functional at the PBEsol lattice constant, as shown in Fig.~\ref{fig:features}(c). The corresponding estimates are 1.67~eV, 1.95~eV, and 2.22~eV, which are in excellent agreement with those obtained using the scissor-corrected spectrum. This analysis demonstrates that the band gaps estimated using the Tauc method are sensitive not only to the fundamental band gap but also to the underlying electronic dispersion features.

%%%%%%%%%%%%%%%%%%%%%%%%%%%%%%%%%%%%%%%%%%%%%%%%%%%%%%%%%%%%%%%%%%%%%%%%%

\subsection{\label{sec:level2}Bandgap from Electrical Conductivity}

The band gap of an intrinsic semiconductor can also be estimated from electrical conductivity measurements, which reflect the strong temperature dependence of the carrier density\cite{ashcroft1976solid}. This approach, however, is valid only when the conductivity represents that of an ideally pure and defect-free material, i.e., the intrinsic conductivity\cite{ashcroft1976solid}. This condition itself provides sufficient motivation to perform an analysis (hereafter referred to as Arrhenius analysis), analogous to the Tauc analysis, using theoretically calculated electrical conductivity. In general, the temperature dependence of electrical conductivity arises from contributions from both the relaxation time, $\tau$, and the carrier density, $n$. In intrinsic semiconductors, the temperature dependence arising from $n$ is generally considered dominant compared with that arising from $\tau$, leading to an increase in conductivity with temperature\cite{ashcroft1976solid}. However, neglecting the temperature dependence of $\tau$ may not always be justified and can influence the resulting conductivity. Since such band-gap estimates rely on temperature-dependent conductivity measurements, it is therefore important to understand how temperature affects the electrical conductivity of a material.

Even if we assume that the band dispersions and band gap do not change with increasing temperature, the electronic occupations still change according to the Fermi–Dirac distribution. Consequently, electrons from states in the vicinity of the VBM, for which the energy separation from the conduction-band minimum is larger than the fundamental band gap, can also contribute to thermally activated transport. This effect becomes even more interesting in the case of multiple valence bands and conduction bands, as observed in the present compounds, where the VBM consists of three bands. With increasing temperature, the relative contributions of these bands to transport can change, allowing charge carriers to experience different band dispersions and effective masses at different temperatures. This can lead to variations in electrical conductivity and, consequently, changes in the slope of the Arrhenius plot and the resulting band-gap estimates. Such effects are therefore important to consider when assessing the accuracy of conductivity-based band-gap estimation, since applying the same treatment across different temperatures may yield an apparent or effective band-gap estimate rather than the fundamental band gap.

\begin{figure}[htbp]
\centering

\begin{minipage}{0.38\textwidth}
    \centering
    \includegraphics[width=\linewidth]{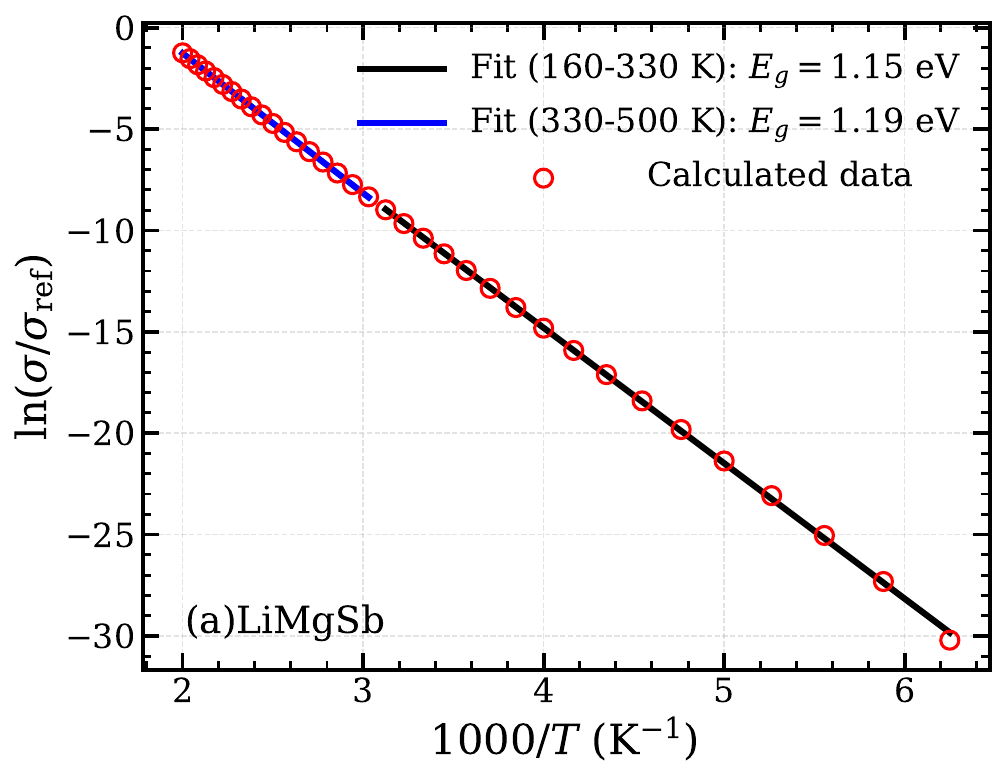}
    
\end{minipage}
\hfill
\begin{minipage}{0.38\textwidth}
    \centering
    \includegraphics[width=\linewidth]{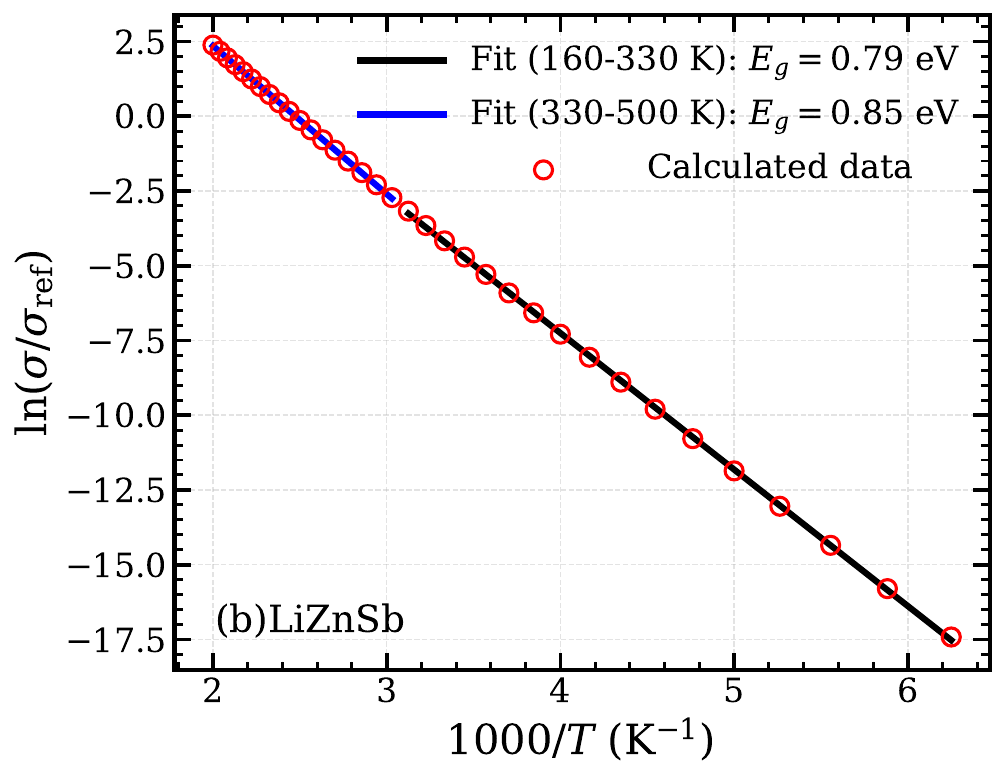}
    
\end{minipage}

 \caption{Arrhenius plots of the electrical conductivity,$\sigma$ calculated within CRTA for LiMgSb (a) and LiZnSb (b). The solid lines represent linear fits to the calculated data (red circles).}

\label{fig:tran_gap}
\end{figure}

We now employ the commonly used method for estimating the band gap from electrical conductivity data. For this purpose, we calculated $\sigma$ for both LiXSb (X = Zn, Mg) over the temperature range of 160--500~K, in accordance with Ref.~\cite{2}, within the CRTA. Although the CRTA may not be sufficient to obtain quantitatively accurate values of $\sigma$, such accuracy is not our primary concern here. Moreover, since $\sigma$ is calculated using a constant $\tau=10^{-14}~\mathrm{s}$, its temperature dependence arises solely from that of the carrier density, $n$. Hence, these data provide an ideal test case for the Arrhenius analysis. We further calculated $\ln(\sigma/\sigma_{\mathrm{ref}})$, where $\sigma_{\mathrm{ref}}=1~\mathrm{S\,m^{-1}}$, and plotted it as a function of $1000/T$, as shown in Fig.~\ref{fig:tran_gap}. According to the Arrhenius equation\cite{methods,2}, the activation energy, $E_a$, can be obtained as $E_a=1000k_B\times m$, where $m$ is the slope of the Arrhenius plot. Finally, the band gap is estimated using $E_g=2E_a$\cite{ashcroft1976solid,methods,2}.

\begin{table}[htbp]
\caption{Band gaps estimated from Arrhenius analysis of electrical conductivity over different temperature ranges. Values in parentheses indicate the overestimation with respect to  $E_g^c$.}
\label{tab:arrhenius_gap}
\begin{ruledtabular}
\begin{tabular}{ccc}
Temperature range (K) & LiMgSb (eV) & LiZnSb (eV) \\
\hline
160--330 & 1.15 (0.04) & 0.79 (0.04) \\
330--500 & 1.19 (0.08) & 0.85 (0.10) \\
\hline
160--250 & 1.16 (0.05) & 0.77 (0.02) \\
250--500 & 1.17 (0.06) & 0.83 (0.08) \\
\hline
160--500 & 1.16 (0.05) & 0.81 (0.06) \\
\hline
500--750 & 1.24 (0.13) & 0.93 (0.18) \\
750--1000 & 1.31 (0.20) & 1.03 (0.28) \\
\hline
500--1000 & 1.27 (0.16) & 0.97 (0.22) \\
\hline
160--1000 & 1.18 (0.07) & 0.85 (0.10) \\
\end{tabular}
\end{ruledtabular}
\end{table}

Different temperature regions were chosen for fitting the theoretically calculated \(\sigma\). First, Arrhenius analysis was performed over the temperature ranges of 160–330~K and 330–500~K, in accordance with the study on LiMgSb reported in Ref.~\cite{2}. The corresponding plots for LiMgSb and LiZnSb are shown in Figs.~\ref{fig:tran_gap}(a) and (b), respectively, and the estimated band gaps are tabulated in Table~\ref{tab:arrhenius_gap}. The overestimations with respect to the theoretically calculated band gaps (hereafter denoted by \(E_g^c\)) are presented in parentheses. We then chose the best linear regions, corresponding to the temperature ranges of 160–250~K and 250–500~K. Lastly, we performed the fitting over the entire temperature range of 160–500~K.

The above analysis provides interesting insights into Arrhenius analysis. Unlike the Tauc method, for which overestimations can be as large as twice the actual \(E_g^c\), Arrhenius plots yield band-gap estimates that are much closer to the \(E_g^c\) values, with overestimations of approximately 2\%–5\% in the lower-temperature ranges. However, these estimates are sensitive to the temperature range selected for fitting, similar to the choice of energy window in the Tauc method. Most electrical conductivity measurements are performed near room temperature and at higher temperatures~\cite{2,t1,t2,t3}. However, our analysis shows that fitting over higher-temperature ranges leads to larger overestimations than fitting over lower-temperature ranges. This can be attributed, in part, to changes in electronic occupations with temperature, as discussed earlier. As expected, the estimates corresponding to the entire temperature range lie between those obtained from the lower- and higher-temperature ranges because of the linear fitting procedure. A similar trend is also observed for LiZnSb, as shown in Fig.~S16 of the SM. These results further support the conclusions drawn from the Arrhenius analysis over the temperature range of 160--500~K, while further demonstrating the increased overestimation at higher temperatures. This analysis shows that, although the underlying electronic band structure is characterized by the same fundamental band gap, the temperature-dependent contributions of different electronic states to electrical transport can influence the effective activation energy extracted from the conductivity data. Hence, we conclude that, for intrinsic semiconductors, band gaps estimated from electrical conductivity measurements performed over lower-temperature ranges are generally closer to the fundamental band gap than those estimated using Tauc analysis.

%%%%%%%%%%%%%%%%%%%%%%%%%%%%%%%%%CONCLUSION%%%%%%%%%%%%%%%%%%%%%%%%%%%%%%%%%%%%%%%%%%
\section{Conclusions}
To conclude, we investigated the band gaps of LiXSb (X = Zn, Mg) using different levels of electronic-structure theory. Within DFT, LDA predicts an indirect band gap for LiZnSb, whereas PBE and PBEsol predict a direct gap. This variation in the predicted band-gap nature originates from the functional-dependent equilibrium volumes, which alter the conduction-band energies at \(\Gamma\), L, and X. The band-gap nature changes only in LiZnSb because the conduction-band energies at these points span an energy range of only 0.15~eV, compared with 0.27--1.26~eV in LiMgSb. These results highlight the limitations of relying on a single exchange-correlation functional to establish the band-gap nature. In contrast, \(G_0W_0\) consistently predicts indirect gaps for both compounds, with the relative ordering of the quasiparticle (QP) band energies showing lower volume sensitivity. For the lowest unoccupied band, the largest QP corrections occur at \(\Gamma\) (\(\approx 1.1\)--1.9~eV), followed by L (\(\approx 0.6\)--1.5~eV) and X (\(\approx 0.3\)--1.0~eV), correlating qualitatively with the difference between \(\Sigma_X\) and \(V_{\mathrm{XC}}\), as well as with the degree of \(s\)-character. Among the occupied bands, the Sb(5s)-dominated band exhibits \(Z_{nk}\) values approximately 0.3--0.8 lower than those of other occupied bands, together with the largest \(\mathrm{Im}(\Sigma_C)\), in both compounds.

Furthermore, our Tauc and Arrhenius analyses of the theoretically calculated absorption coefficients and electrical conductivities, respectively, show that Tauc analysis can overestimate the fundamental band gap by up to a factor of two, whereas Arrhenius estimates deviate by only 2--5\% over lower-temperature ranges. This suggests that electrical conductivity-based estimates are more reliable than optical estimates under appropriate conditions. Both analyses are sensitive to their respective fitting ranges, while Tauc estimates are additionally influenced by the underlying energy dispersions. Moreover, for the same absorption data and fitting range, considering indirect transitions yields lower Tauc estimates than considering direct transitions. Overall, the present study suggests that theoretical band-gap values should preferably be benchmarked against those obtained from Arrhenius analysis of the electrical conductivity of pure, intrinsic materials at low temperatures rather than against those derived from optical measurements.

\section*{Acknowledgements}
The authors acknowledge the computational support provided by the High-Performance Computing (HPC) facility PARAM Himalaya at the Indian Institute of Technology Mandi. N.T. also gratefully acknowledges the constant support and encouragement of his family.

\section*{Data Availability}
The data supporting the findings of this study are presented in the main manuscript and the Supplemental Material.

\section*{References}
\bibliography{ref}
\bibliographystyle{apsrev4-2}
%\begin{thebibliography}{99}
%\end{thebibliography}

\clearpage
\onecolumngrid
\setcounter{section}{0}
\renewcommand{\thesection}{\Roman{section}}

\begin{center}
    {\Large\bfseries Supplemental Material for
    ``Challenges in Bridging Theoretical and Experimental Band-Gap
    Determination Techniques: A Study Using LiXSb (X = Zn, Mg)''}
\end{center}

% Your supplementary content

% --------------------------------------------------
% Supplemental figure and table numbering
% --------------------------------------------------
\renewcommand{\thefigure}{S\arabic{figure}}
\setcounter{figure}{0}

\renewcommand{\thetable}{ST\arabic{table}}
\setcounter{table}{0}
% ==================================================
% Supplemental Material
% ==================================================
\section{Additional Results}

\begin{figure}[h]
    \centering
    \includegraphics[width=0.6\textwidth]{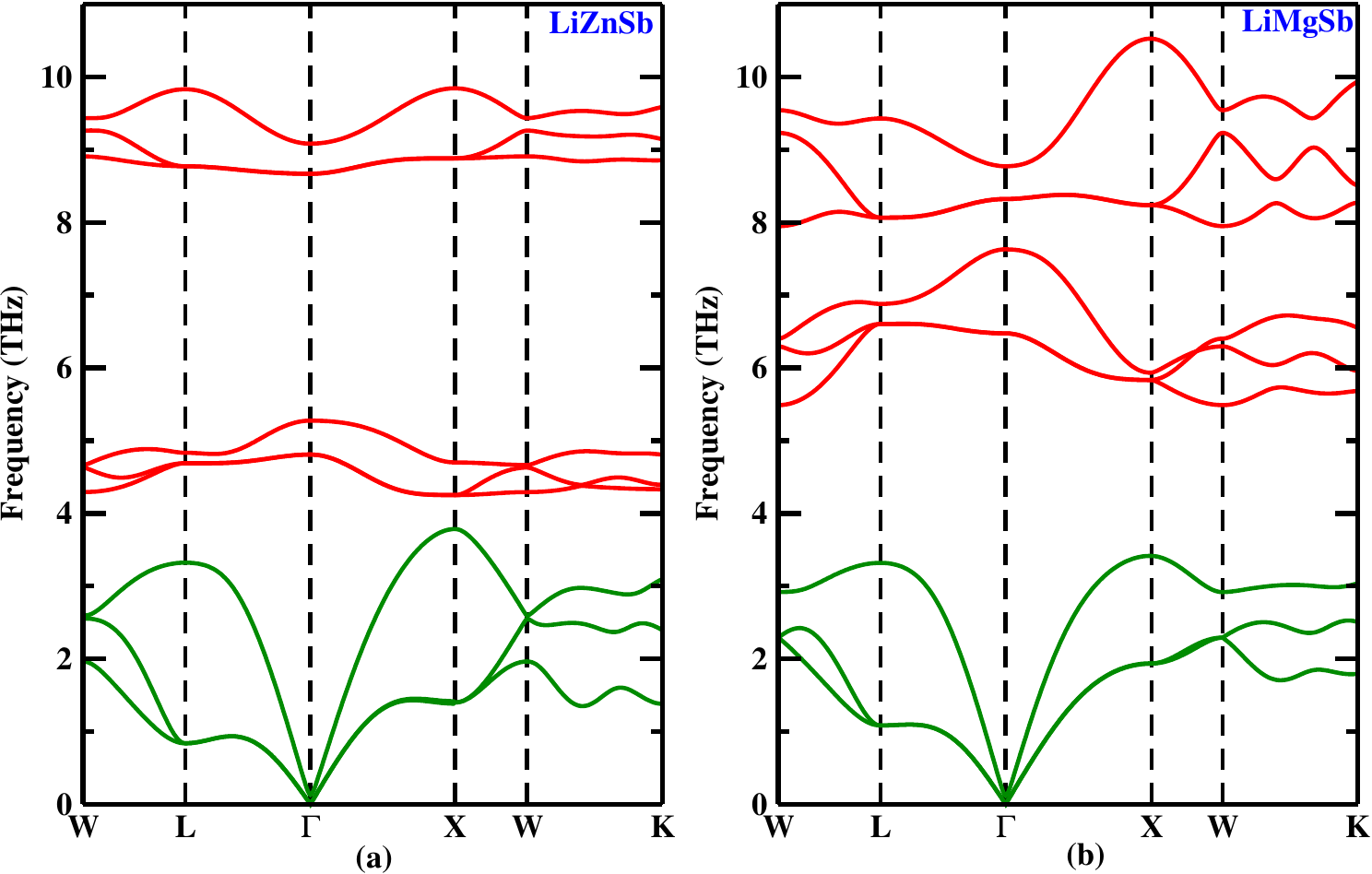}
    \caption{Phonon dispersions of (a) LiZnSb and (b) LiMgSb, calculated using PBEsol with a $4\times4\times4$ $k$-grid and a $2\times2\times2$ $q$-grid. LO--TO splitting near the $\Gamma$ point is included in the calculations. Each compound has three atoms in its primitive unit cell, giving rise to nine phonon branches: three acoustic (green) and six optical (red) modes. The absence of imaginary phonon frequencies confirms the dynamical stability of both compounds.}
    \label{fig:s1}
\end{figure}

\begin{figure}[!htbp]
    \centering
    \includegraphics[width=0.7\columnwidth]{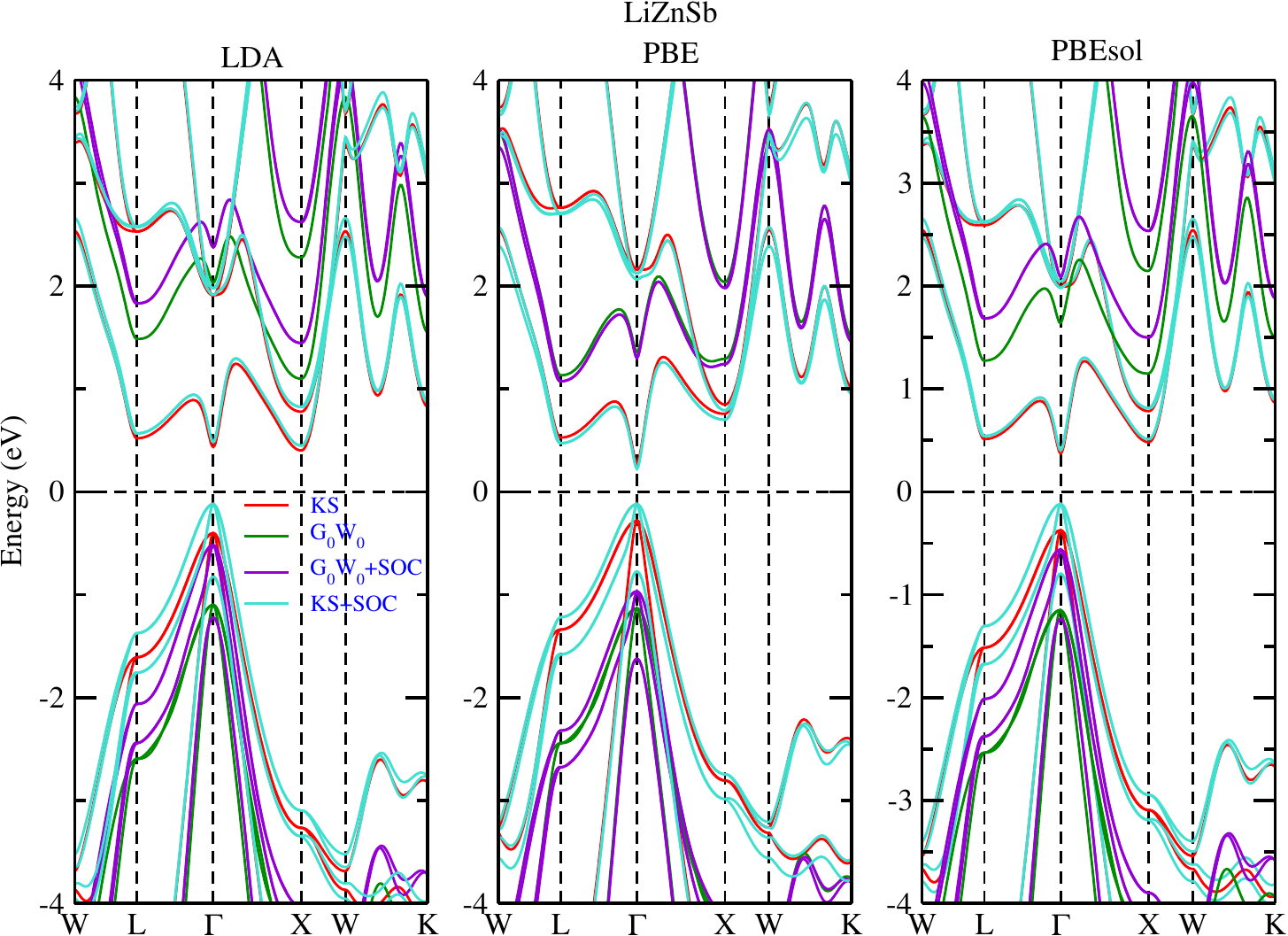}
    \caption{Band structures of LiZnSb calculated using the LDA, PBE, and PBEsol functionals along the high-symmetry path $W-L-\Gamma-X-W-K$. The optimized lattice parameter obtained with each functional is used in the corresponding calculation. The Fermi level is set to $0~\mathrm{eV}$ (horizontal dotted line), and the vertical dotted lines indicate the high-symmetry points.}
    \label{fig:s2}
\end{figure}

\begin{figure}[!htbp]
    \centering
    \includegraphics[width=0.7\columnwidth]{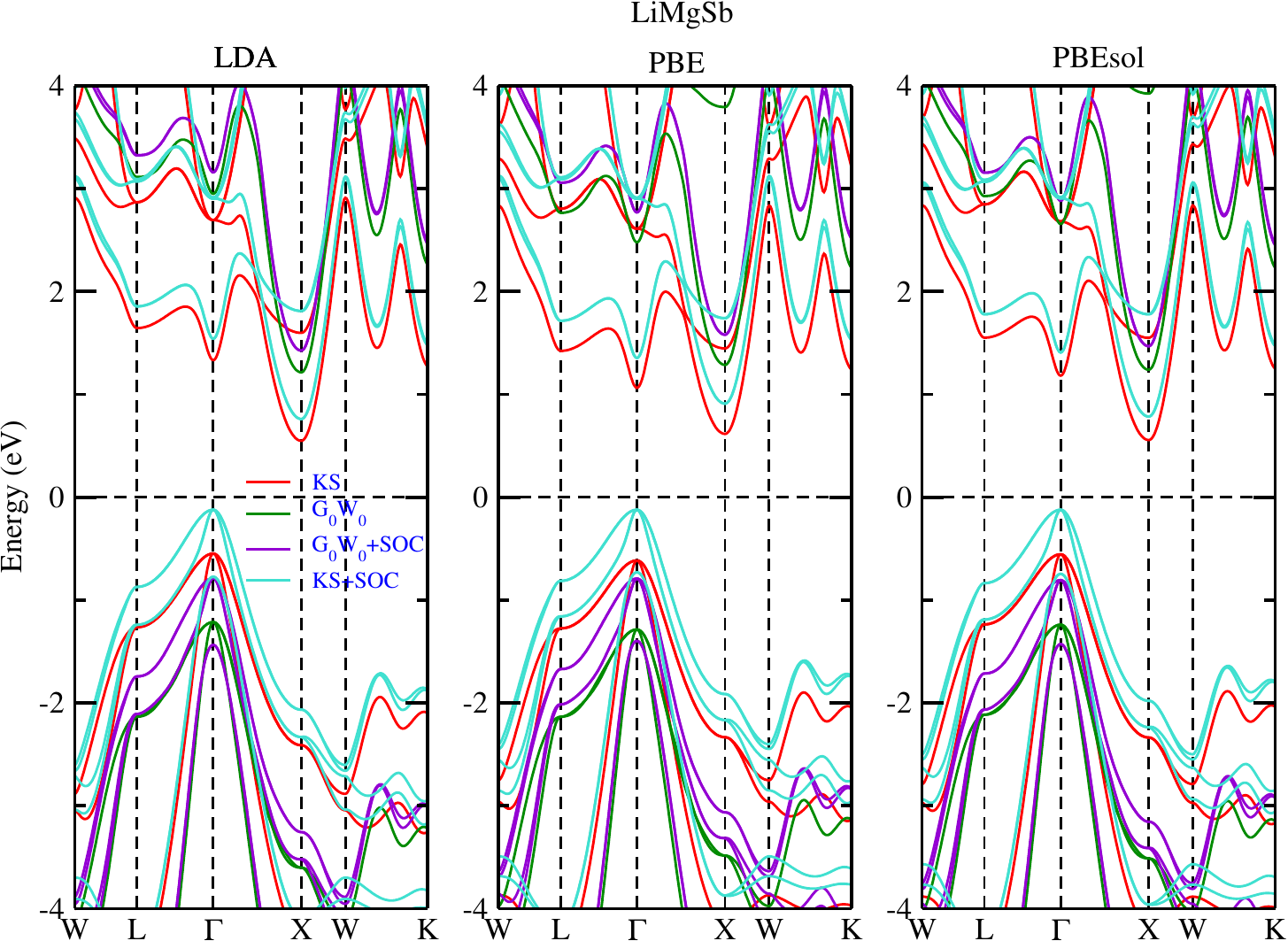}
    \caption{Band structures of LiMgSb calculated using the LDA, PBE, and PBEsol functionals along the high-symmetry path $W-L-\Gamma-X-W-K$. The optimized lattice parameter obtained with each functional is used in the corresponding calculation. The Fermi level is set to $0~\mathrm{eV}$ (horizontal dotted line), and the vertical dotted lines indicate the high-symmetry points.}
    \label{fig:s3}
\end{figure}

\begin{figure}[!h]
    \centering
    \subfloat[]{\label{fig:dos_zn}\includegraphics[width=0.48\columnwidth]{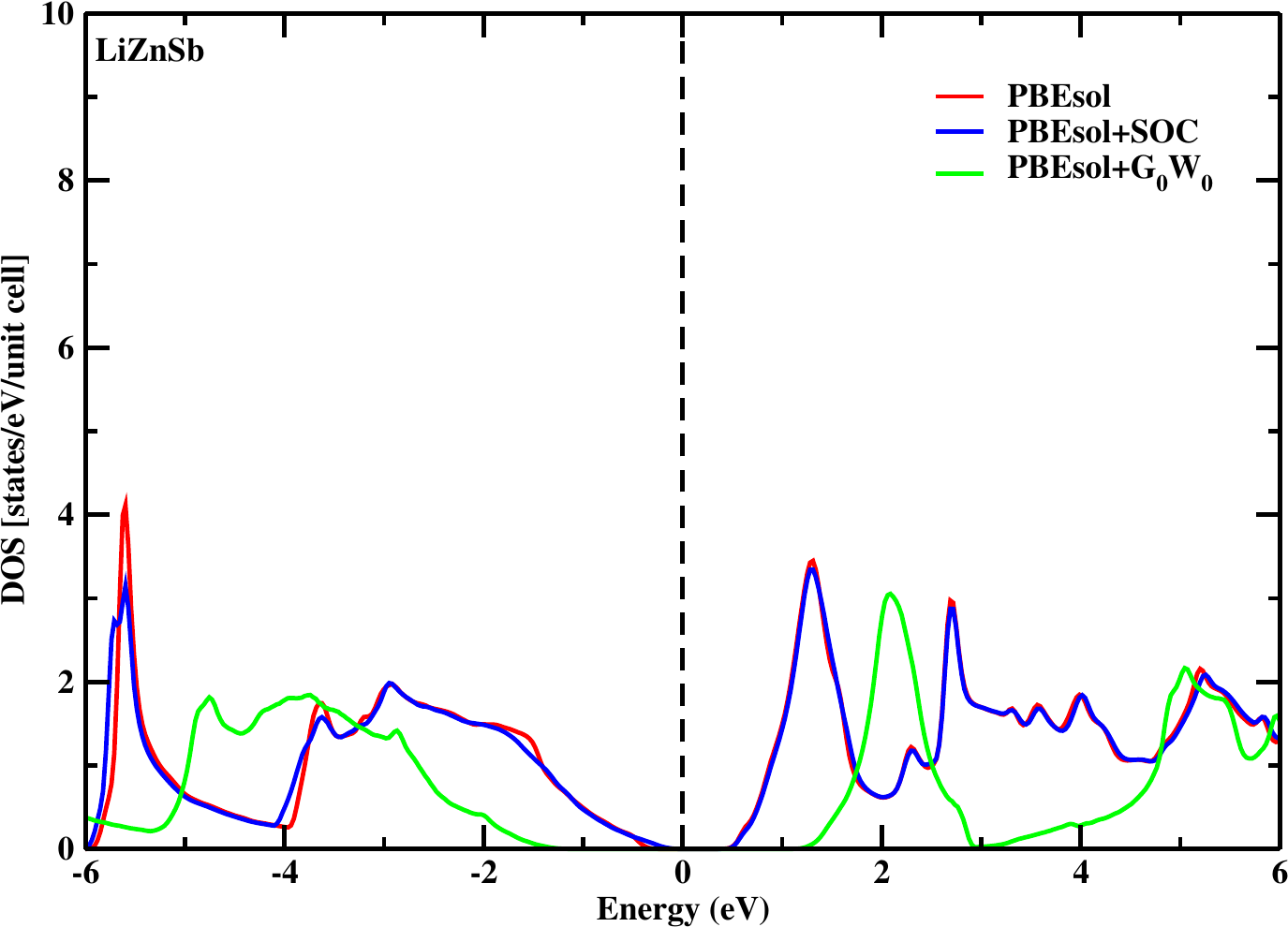}}
    \hfill
    \subfloat[]{\label{fig:dos_mg}\includegraphics[width=0.48\columnwidth]{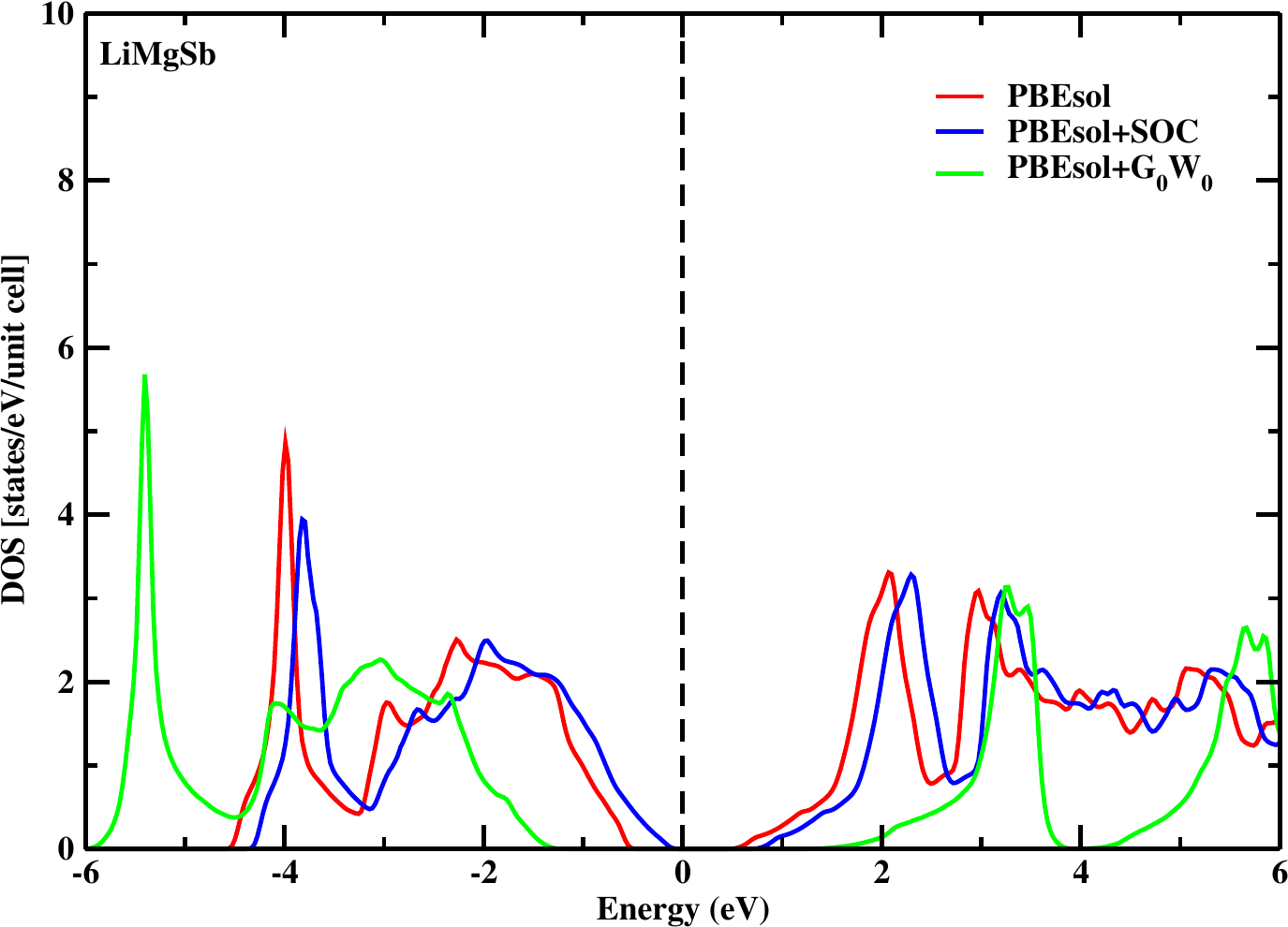}}
    \caption{Total density of states (DOS) of (a) LiZnSb and (b) LiMgSb, with the Fermi level shifted to $0~\mathrm{eV}$. The red, blue, and green lines represent the DOS obtained using PBEsol, PBEsol+SOC, and $G_0W_0$@PBEsol, respectively.}
    \label{fig:s4}
\end{figure}

\begin{figure}[!h]
    \centering
    \subfloat[]{\label{fig:pdos_zn}\includegraphics[width=0.48\columnwidth]{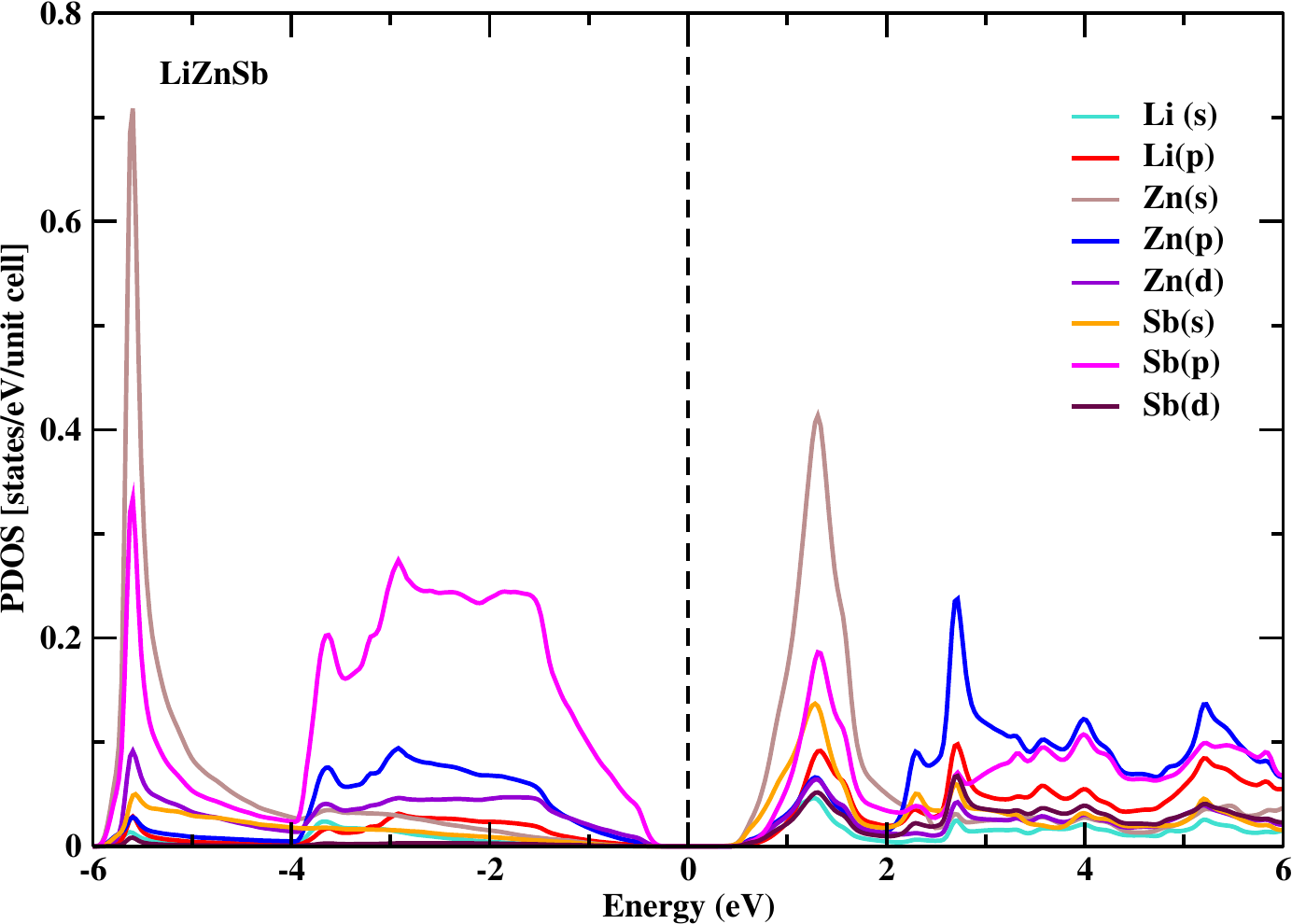}}
    \hfill
    \subfloat[]{\label{fig:pdos_mg}\includegraphics[width=0.48\columnwidth]{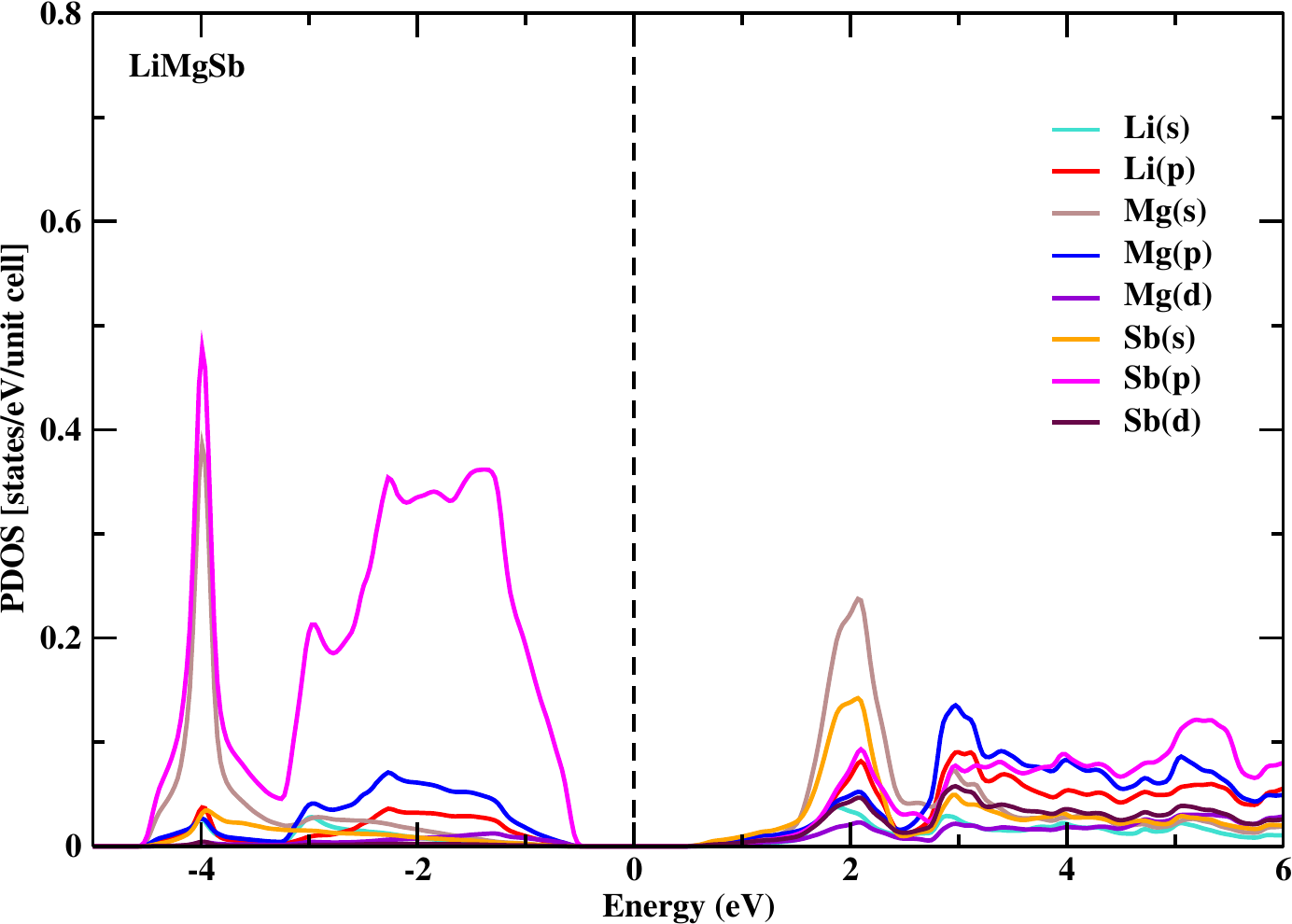}}
    \caption{Partial density of states (PDOS) of (a) LiZnSb and (b) LiMgSb, obtained using the PBEsol functional at the KS level. The Fermi level has been shifted to 0~eV.}
    \label{fig:s5}
\end{figure}

\begin{figure}[!htbp]
    \centering
    \subfloat[]{\label{fig:band_lzn}\includegraphics[width=0.32\columnwidth]{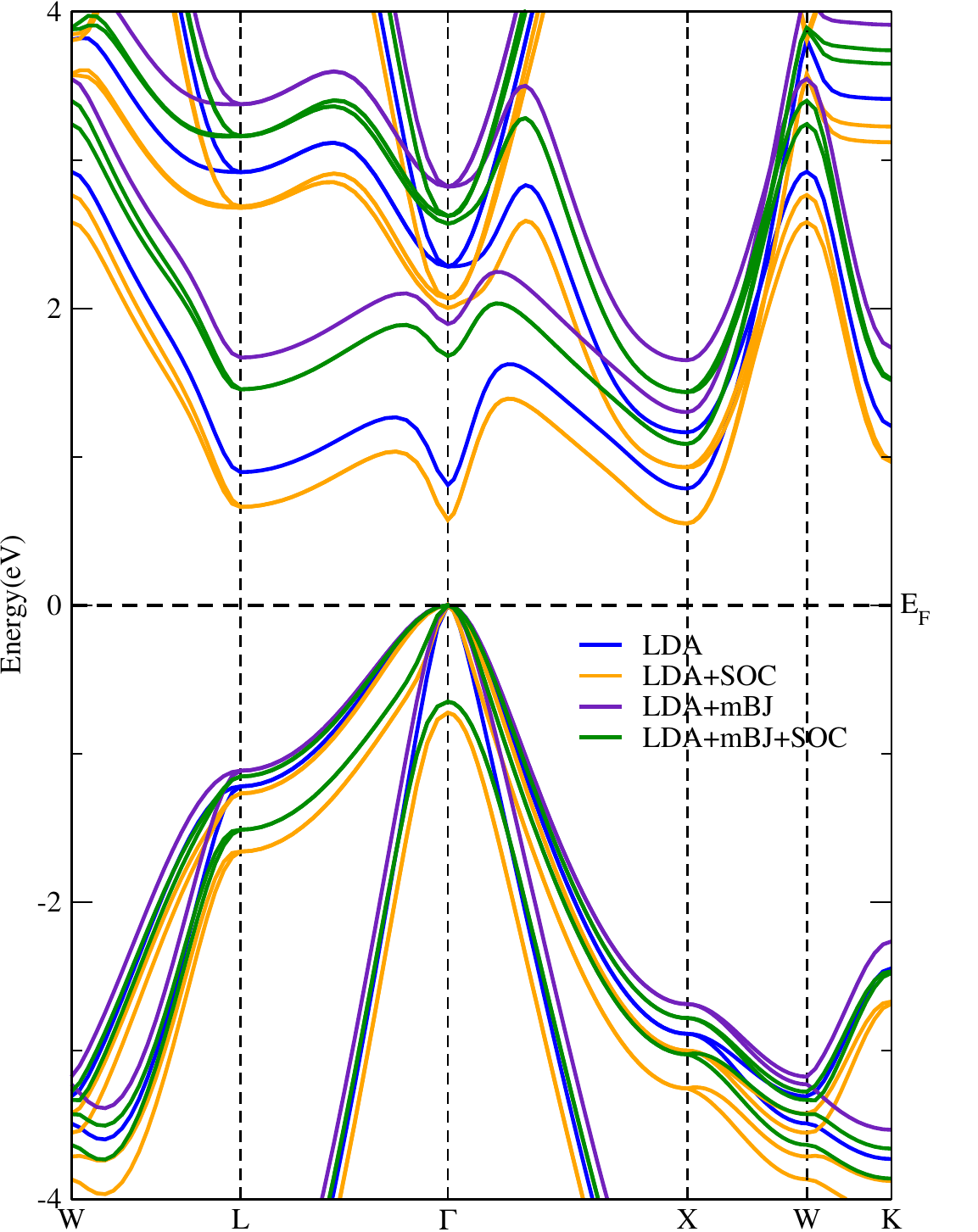}}
    \hfill
    \subfloat[]{\label{fig:band_pzn}\includegraphics[width=0.32\columnwidth]{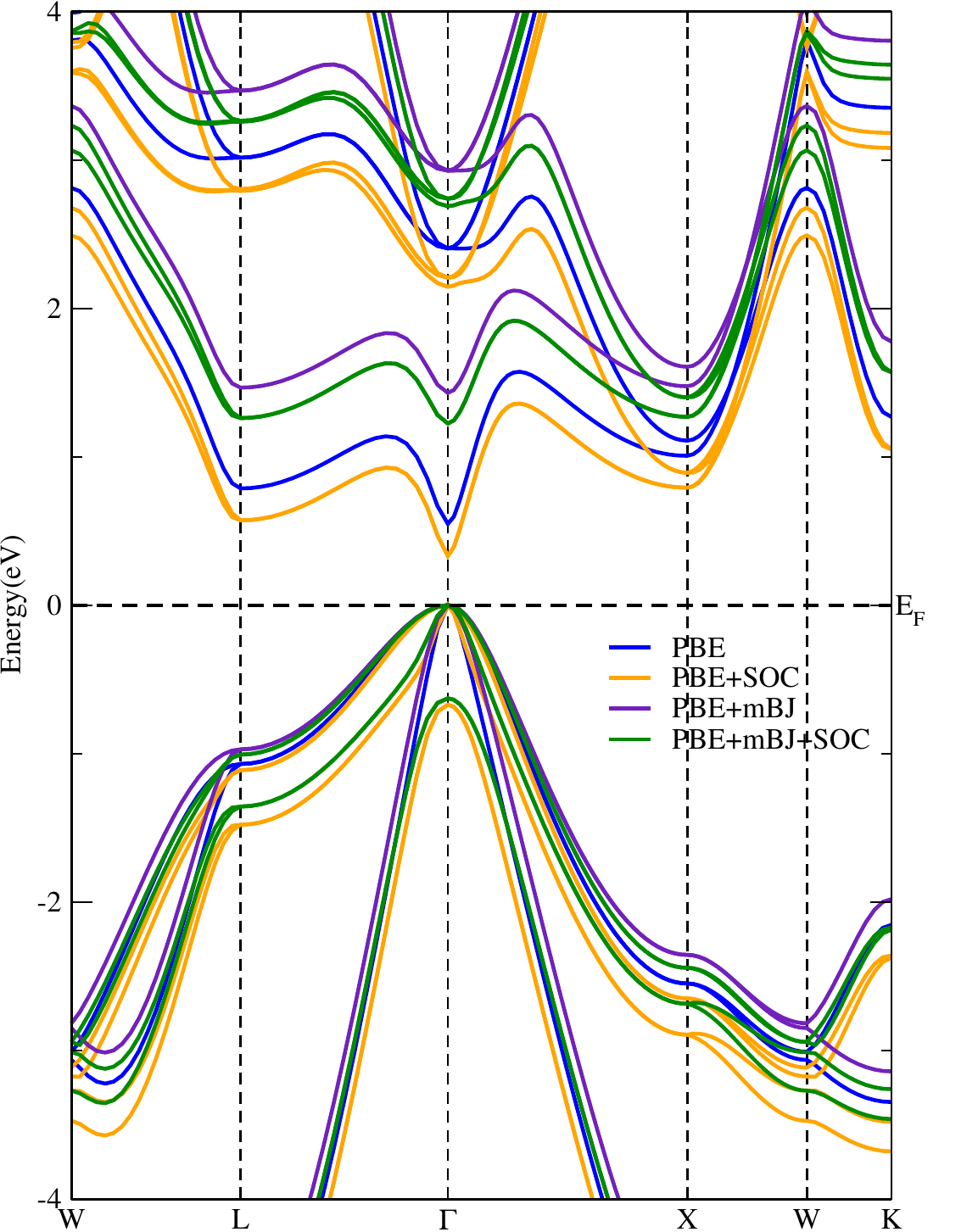}}
    \hfill
    \subfloat[]{\label{fig:band_szn}\includegraphics[width=0.32\columnwidth]{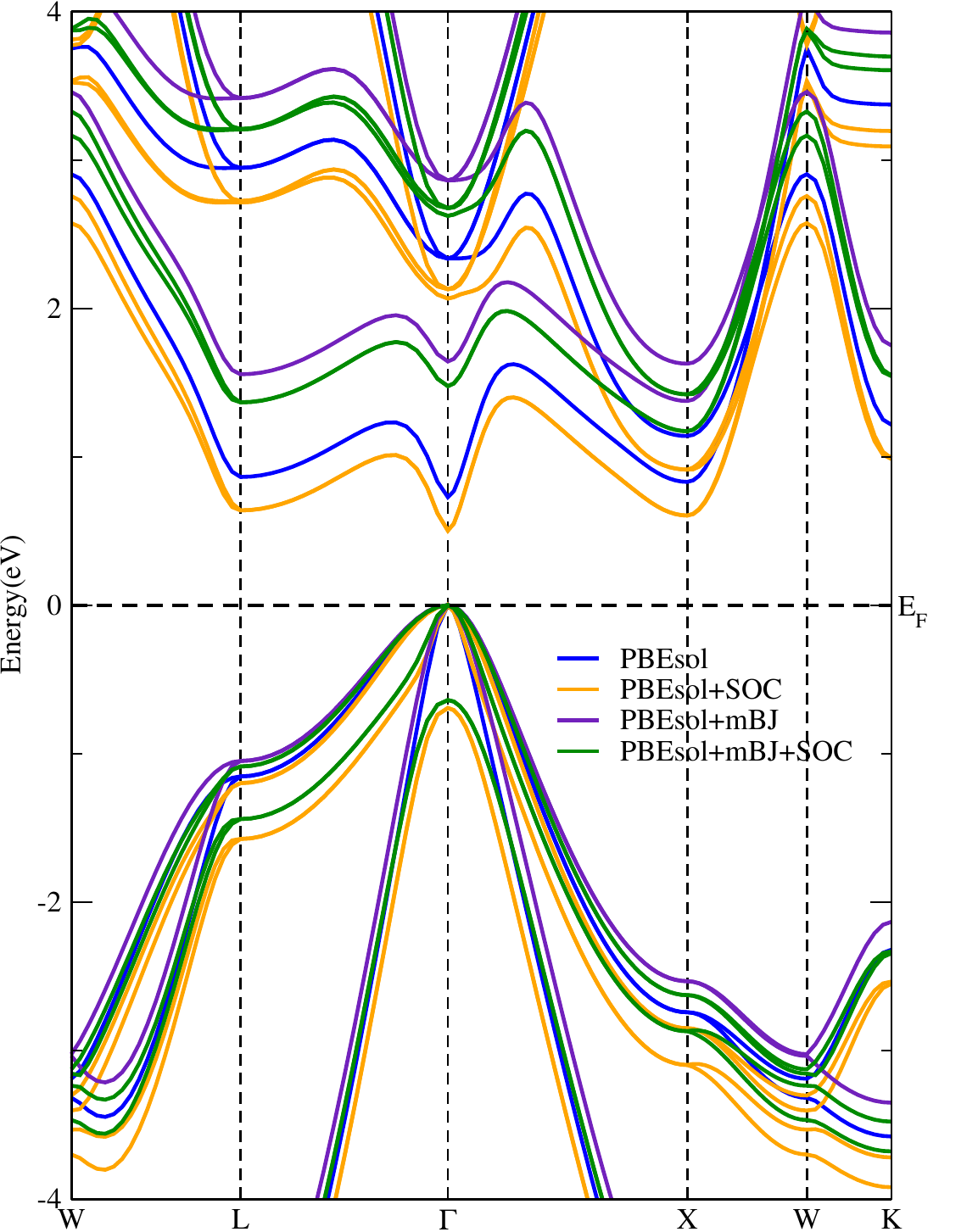}}
    \caption{Band structures of LiZnSb calculated using (a) LDA, (b) PBE, and (c) PBEsol exchange--correlation functionals at different levels of theory, as implemented in WIEN2k. The horizontal dotted line represents the Fermi level at $0~\mathrm{eV}$, while the vertical dotted lines indicate the high-symmetry points.}
    \label{fig:s6}
\end{figure}

\begin{figure}[!htbp]
    \centering
    \subfloat[]{\label{fig:band_lmg}\includegraphics[width=0.32\columnwidth]{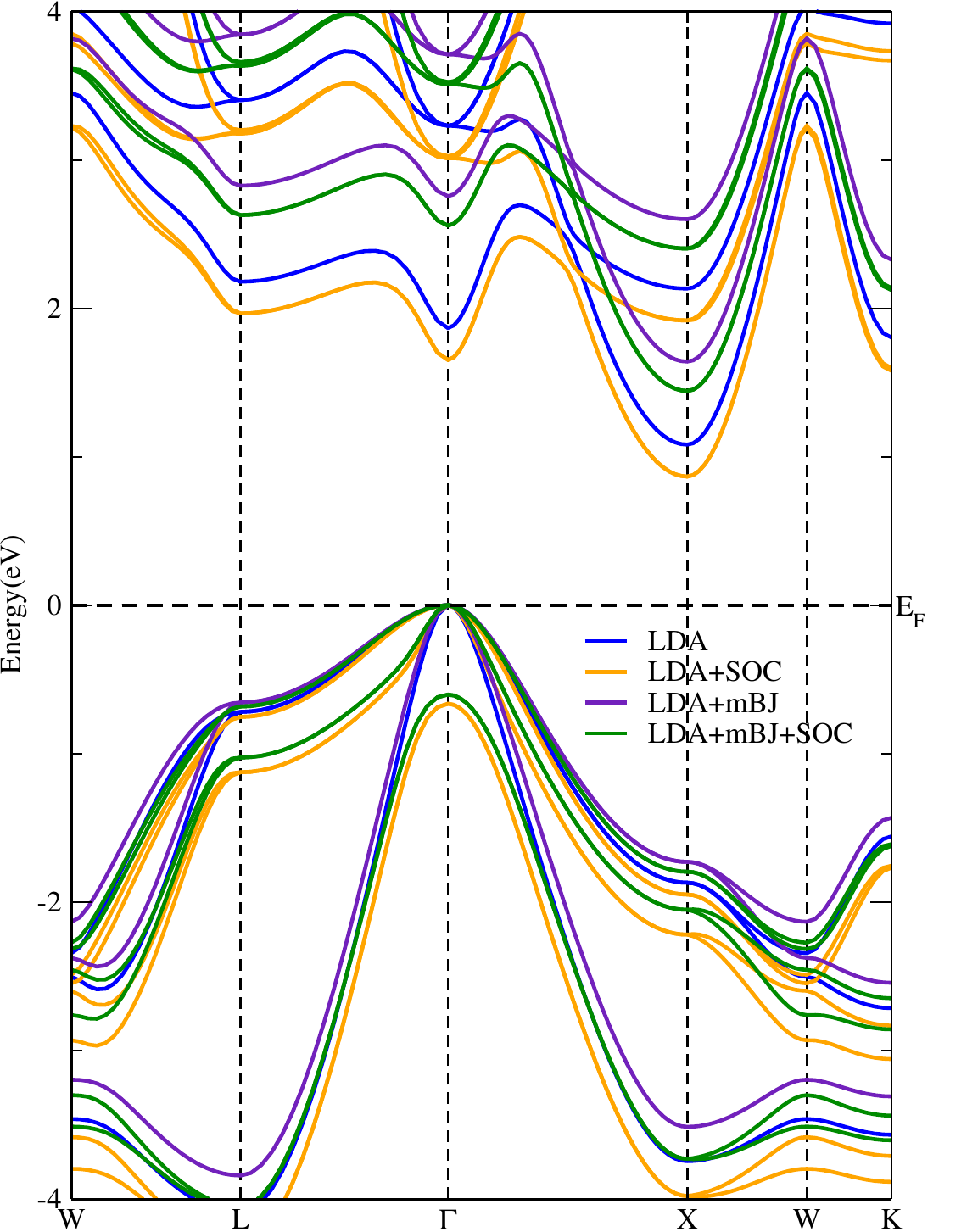}}
    \hfill
    \subfloat[]{\label{fig:band_pmg}\includegraphics[width=0.32\columnwidth]{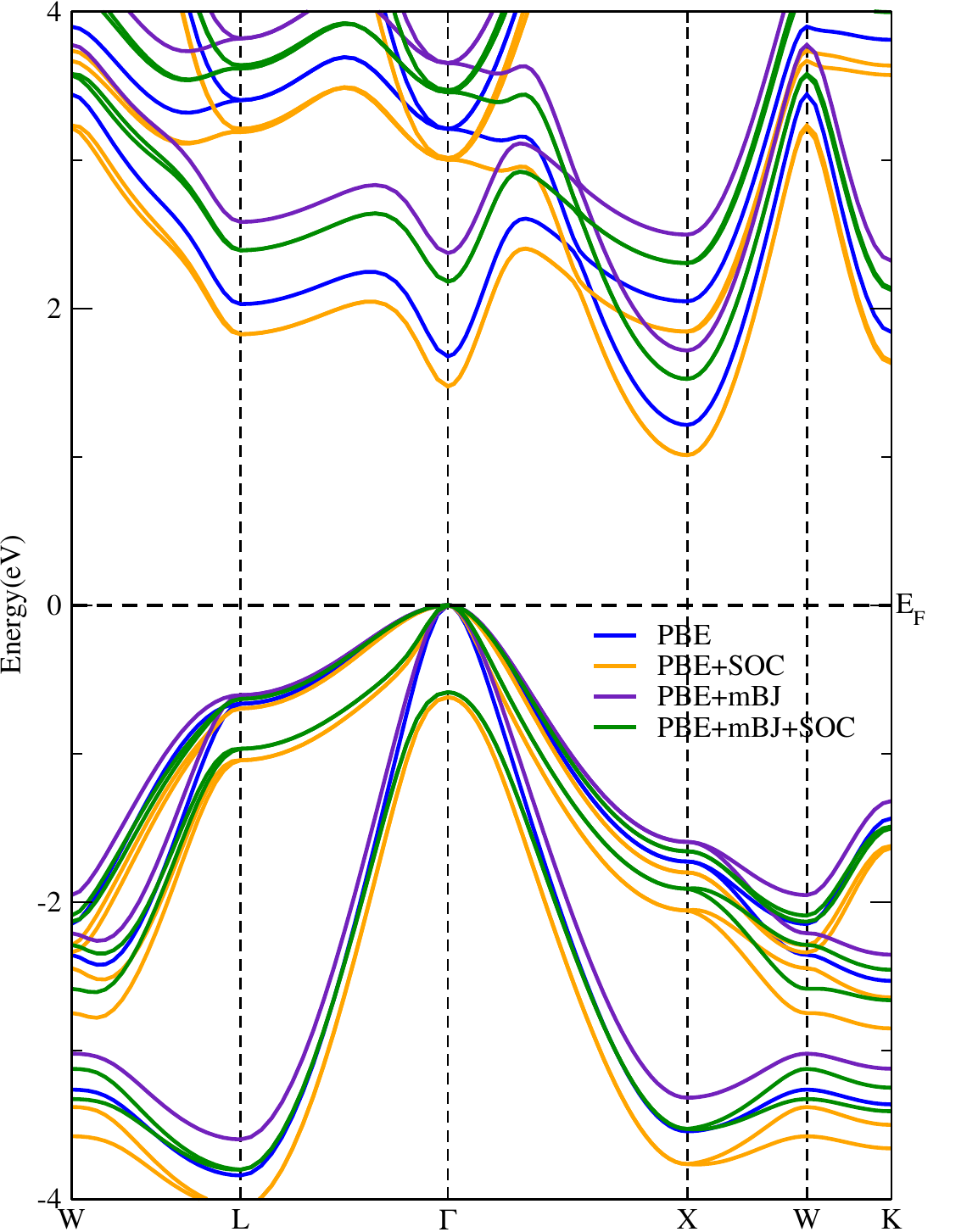}}
    \hfill
    \subfloat[]{\label{fig:band_smg}\includegraphics[width=0.32\columnwidth]{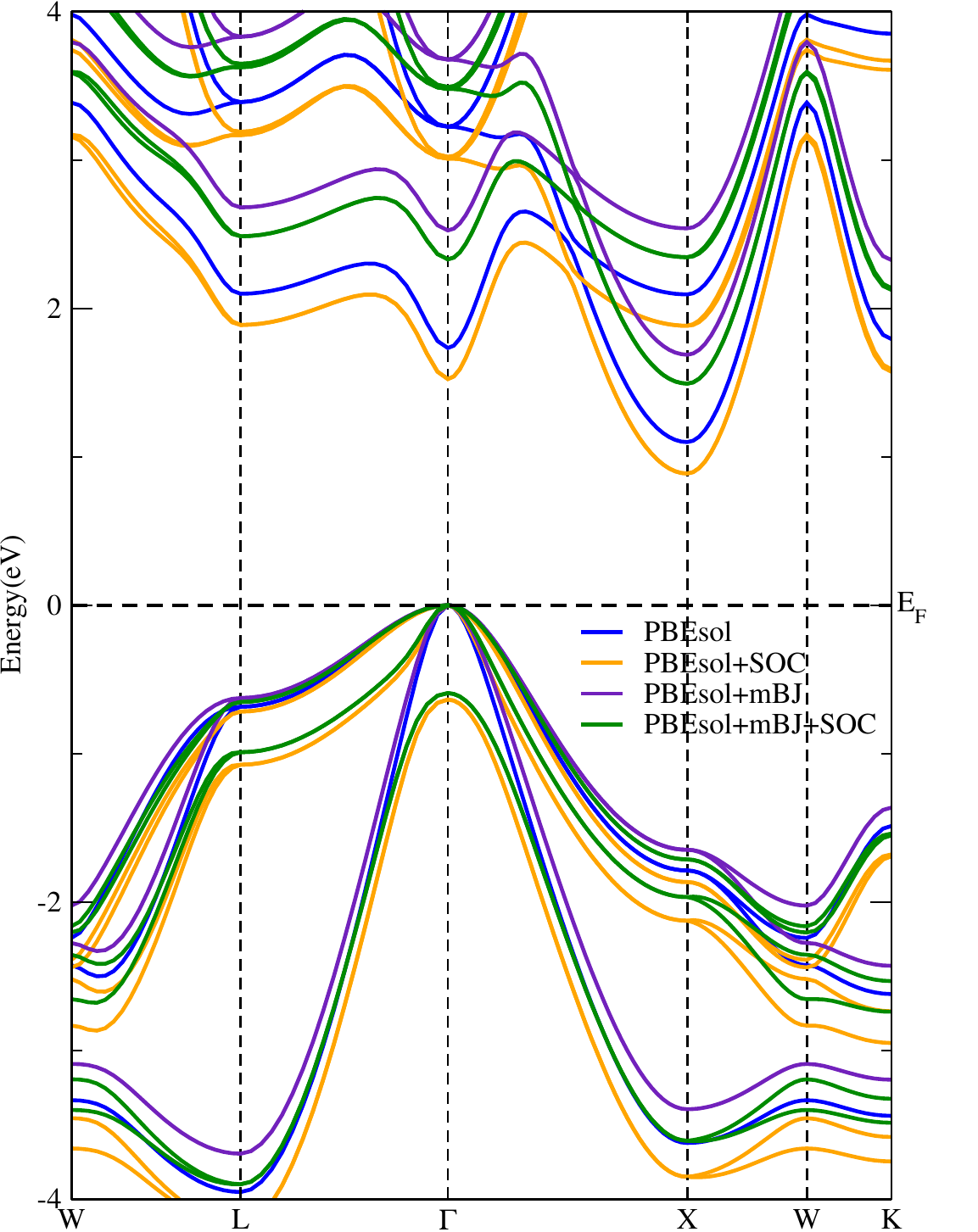}}
    \caption{Band structures of LiMgSb calculated using (a) LDA, (b) PBE, and (c) PBEsol exchange--correlation functionals at different levels of theory, as implemented in WIEN2k. The horizontal dotted line represents the Fermi level at $0~\mathrm{eV}$, while the vertical dotted lines indicate the high-symmetry points.}
    \label{fig:s7}
\end{figure}

\begin{figure}[!htbp]
    \centering
    \includegraphics[width=0.7\columnwidth]{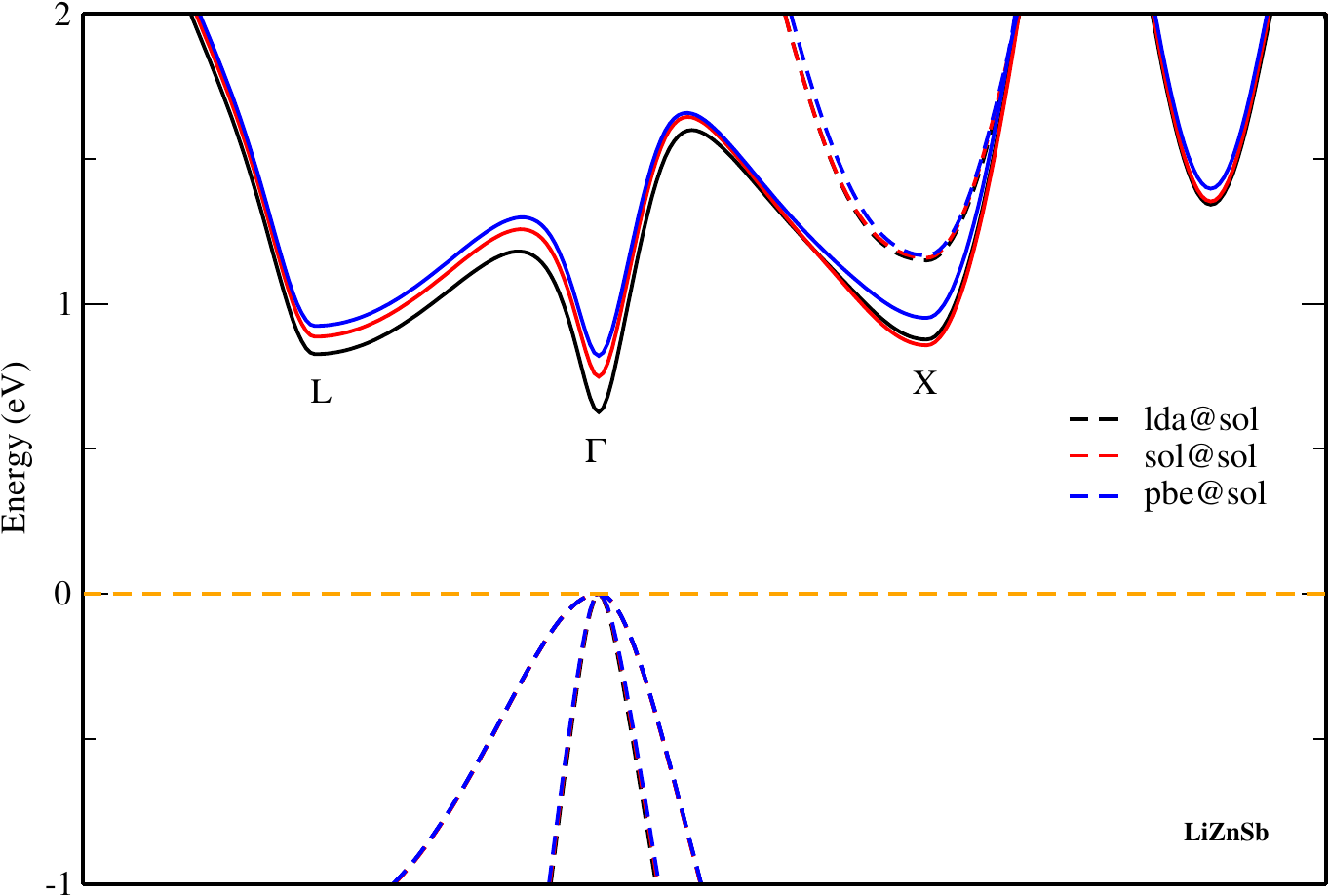}
    \caption{Band structures of LiZnSb calculated using the LDA, PBEsol, and PBE functionals at the PBEsol-optimized lattice constant along the high-symmetry path $L-\Gamma-X$. The VBM is shifted to $E_F = 0$~eV to highlight the relative changes in the lowest conduction-band energies.}
    \label{fig:s8}
\end{figure}

\begin{figure}[!htbp]
    \centering
    \includegraphics[width=0.7\columnwidth]{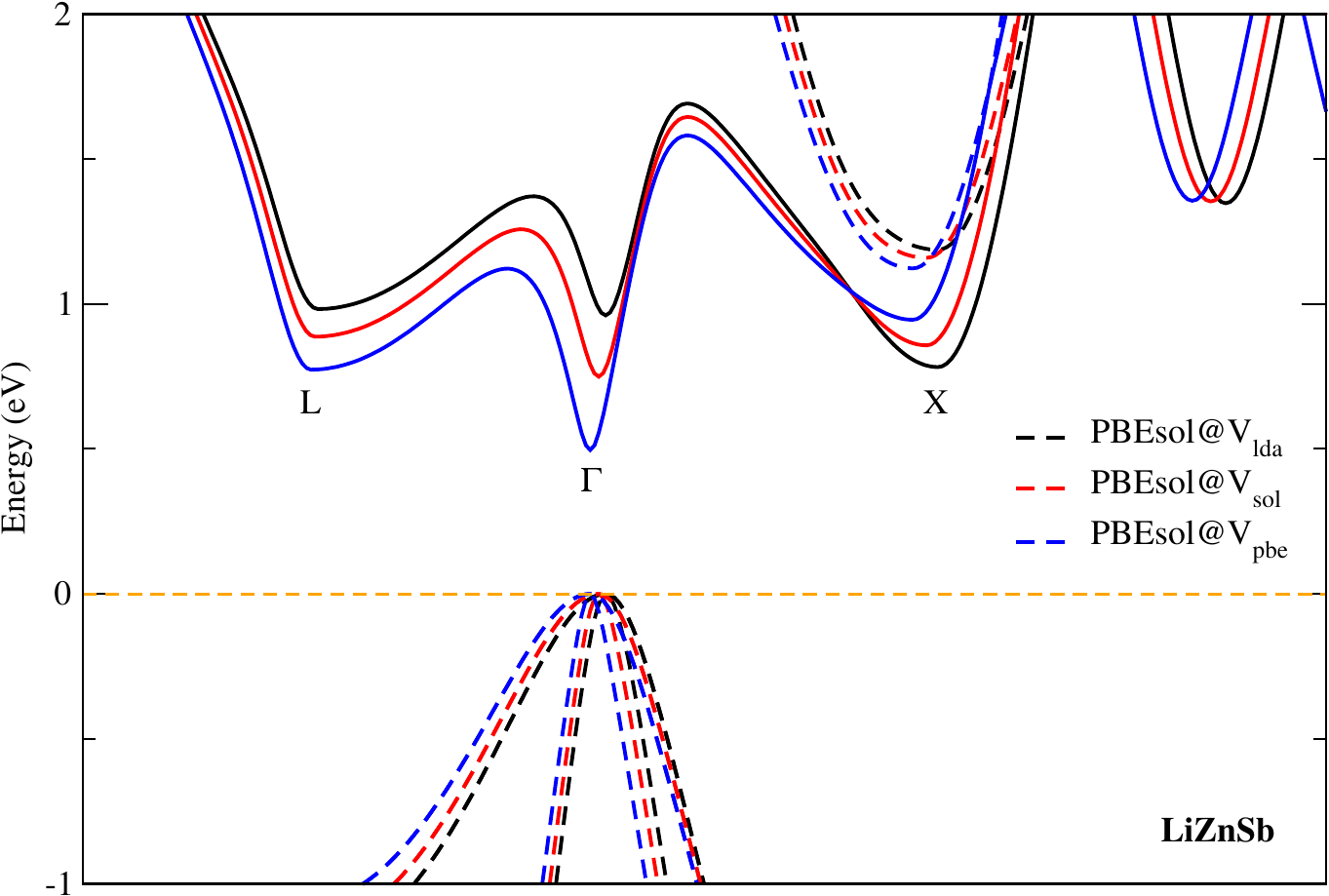}
    \caption{Band structures of LiZnSb calculated using the PBEsol functional at the LDA-, PBE-, and PBEsol-optimized lattice constants. The VBM is shifted to $E_F = 0$~eV to highlight the relative changes in the lowest conduction-band energies at $L$, $\Gamma$, and $X$.}
\label{fig:s9}
\end{figure}

\begin{table}[htbp]
    \centering
    \caption{Percentage increase in volume and corresponding shifts in the band energies at the $L$, $\Gamma$, and $X$ points of LiMgSb, relative to their respective values at the LDA-optimized volume.}
    \label{tab:volume_bandshift_mg}
    \begin{tabular}{c ccc}
        \hline\hline
        Volume increase (\%) & $\Delta E_L$ (eV) 
        & $\Delta E_{\Gamma}$ (eV) & $\Delta E_X$ (eV) \\
        \hline
        0.00 & 0.000 & 0.000 & 0.000 \\
        4.25 & -0.142 & -0.214 & 0.051 \\
        7.21 & -0.235 & -0.355 & 0.083 \\
        \hline\hline
    \end{tabular}
\end{table}

\begin{figure}[!htbp]
    \centering
    \includegraphics[width=0.7\columnwidth]{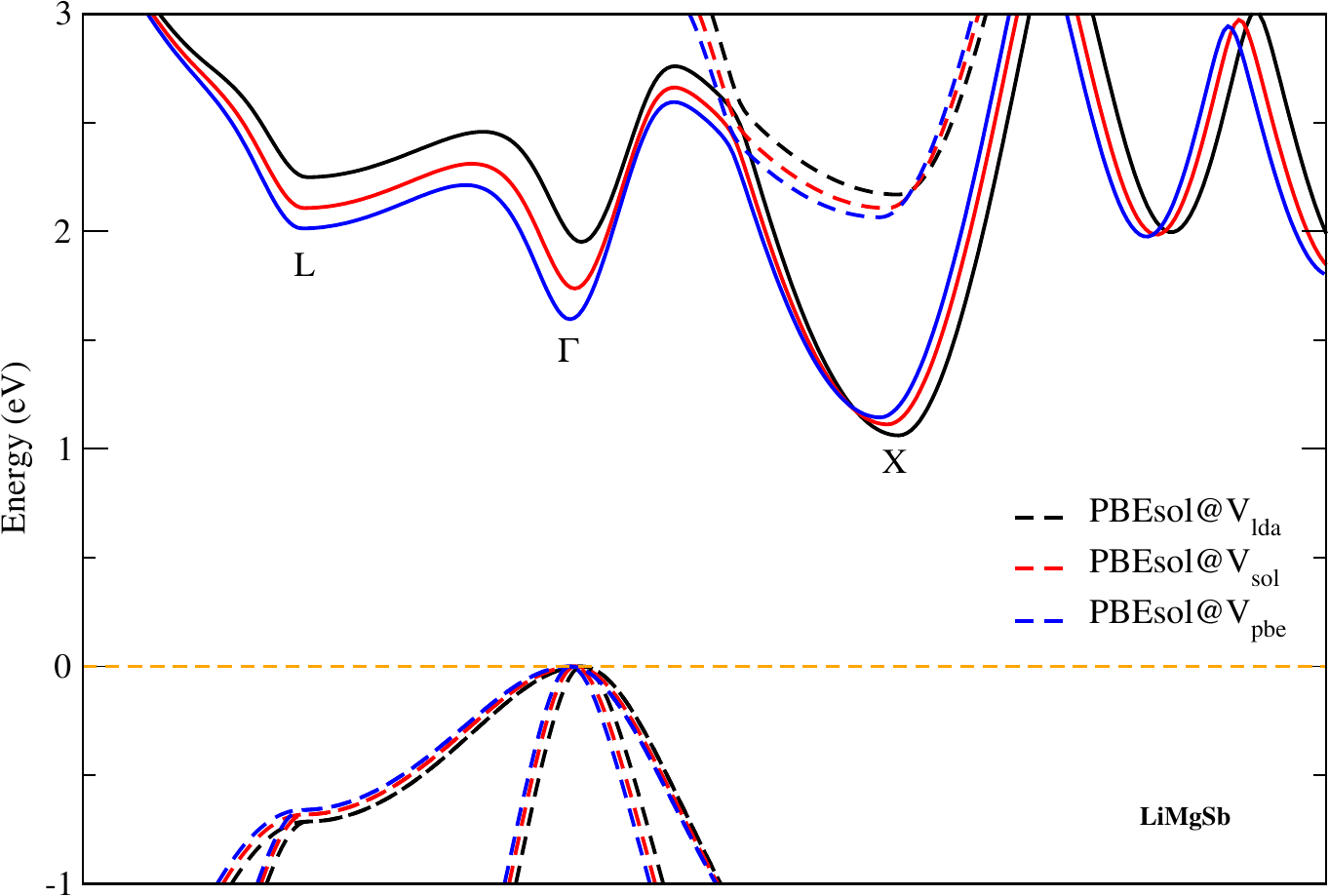}
    \caption{Band structures of LiMgSb calculated using the PBEsol functional at the LDA-, PBE-, and PBEsol-optimized lattice constants. The VBM is shifted to $E_F = 0$~eV to highlight the relative changes in the lowest conduction-band energies at $L$, $\Gamma$, and $X$.}
    \label{fig:s10}
\end{figure}

\begin{figure}[!htbp]
    \centering
    \includegraphics[width=0.7\columnwidth]{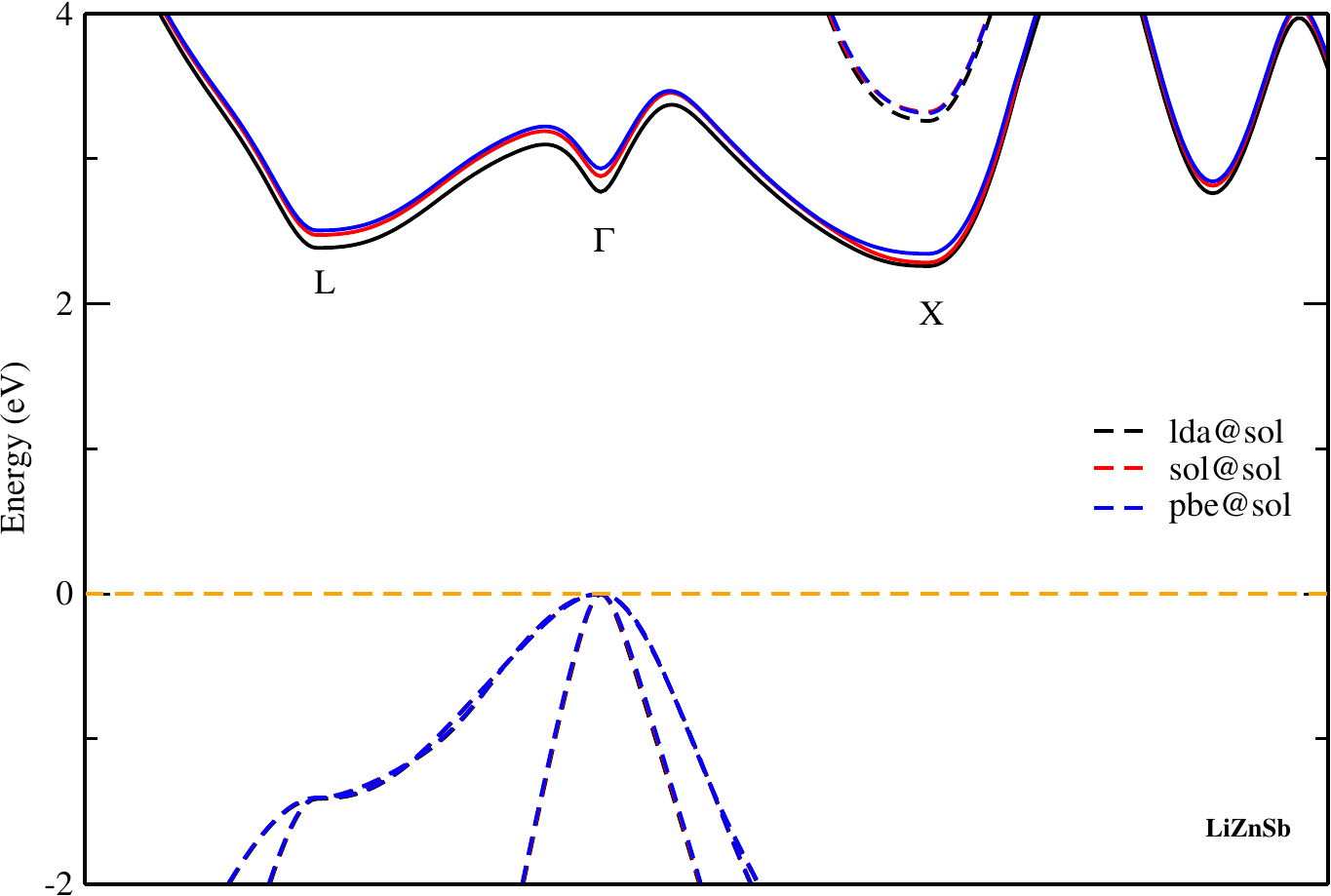}
    \caption{Quasiparticle (QP) band structures of LiZnSb obtained from $G_0W_0$ using the LDA, PBEsol, and PBE functionals at the PBEsol-optimized lattice constant. The VBM is shifted to $E_F = 0$~eV to highlight the relative changes in the lowest conduction-band energies at $L$, $\Gamma$, and $X$.}
    \label{fig:s11}
\end{figure}

\begin{figure}[!htbp]
    \centering
    \includegraphics[width=0.7\columnwidth]{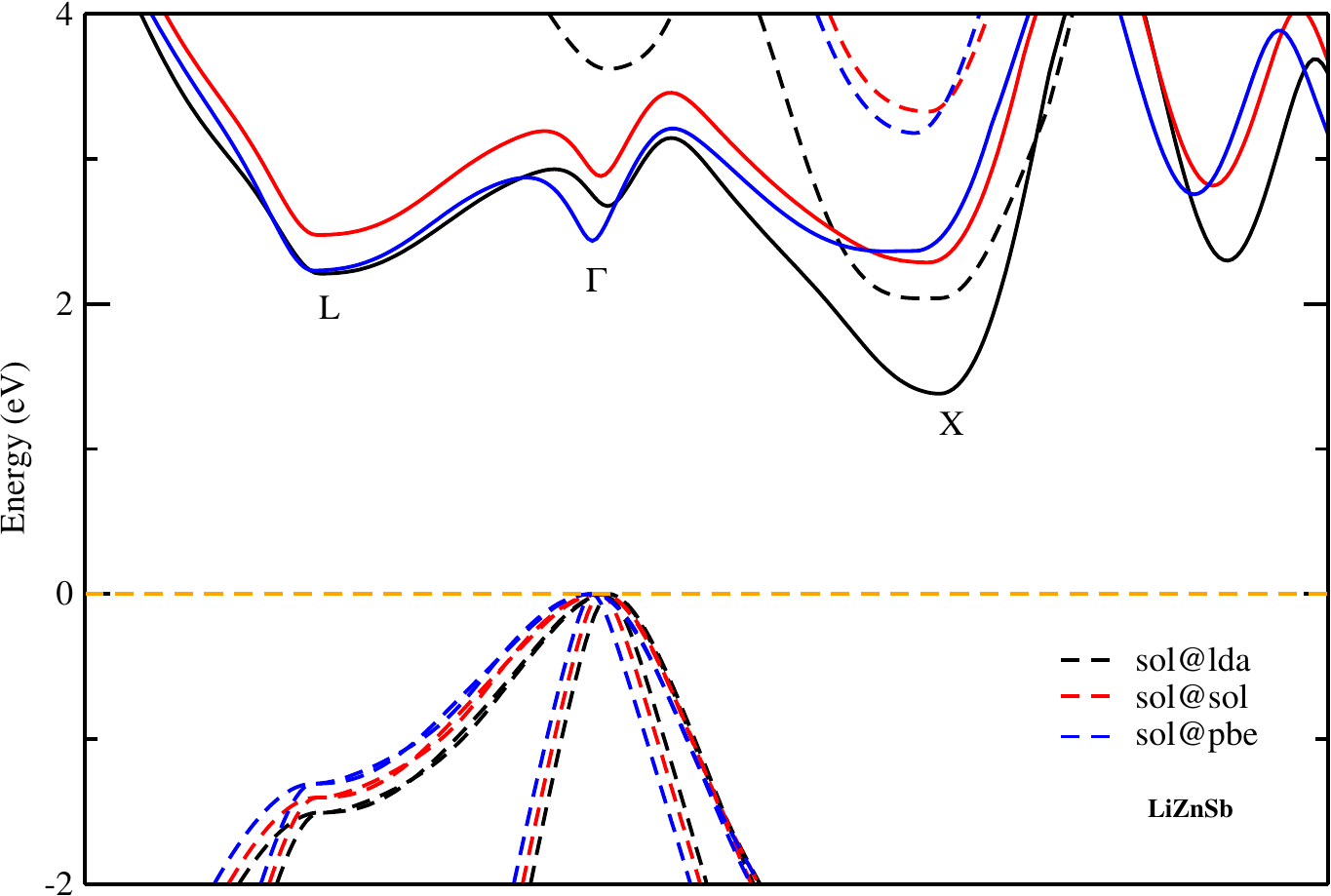}
    \caption{Quasiparticle (QP) band structures of LiZnSb obtained from $G_0W_0$ using the PBEsol functional at the LDA-, PBEsol-, and PBE-optimized lattice constants. The VBM is shifted to $E_F = 0$~eV to highlight the relative changes in the lowest conduction-band energies at $L$, $\Gamma$, and $X$.}
    \label{fig:s12}
\end{figure}

\begin{figure}[htbp]
\centering

\begin{minipage}{0.42\textwidth}
    \centering
    \includegraphics[width=\linewidth]{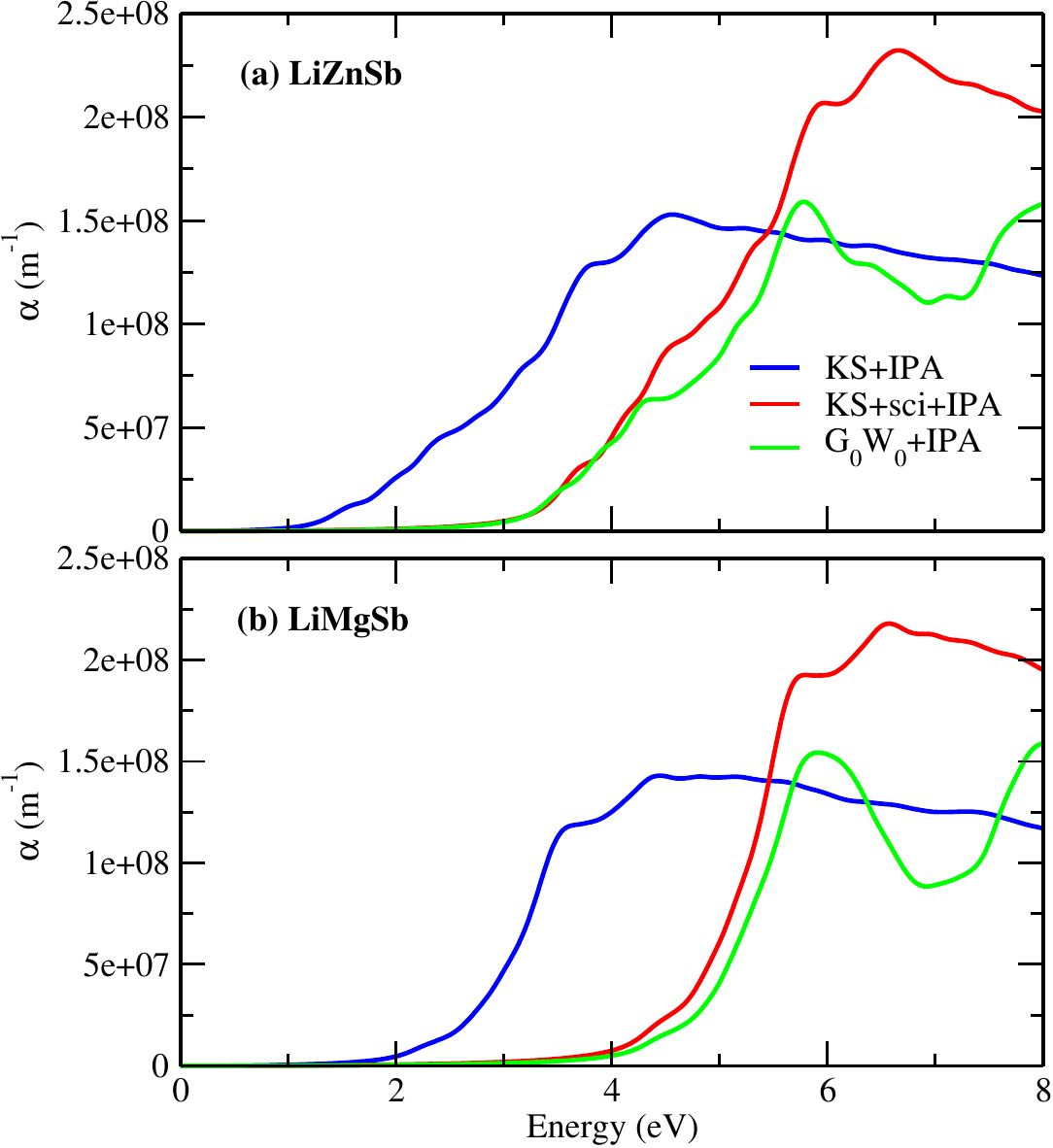}
    
\end{minipage}
\hfill

\caption{Absorption coefficients ($\alpha$) of (a) LiZnSb and (b) LiMgSb calculated using PBEsol within the independent-particle approximation (IPA), using KS eigenenergies (blue), scissor-corrected quasiparticle energies (red), and $G_0W_0$ quasiparticle energies (green).}

\label{fig:s13}
\end{figure}

\begin{figure}[!htbp]
    \centering
    \includegraphics[width=0.7\columnwidth]{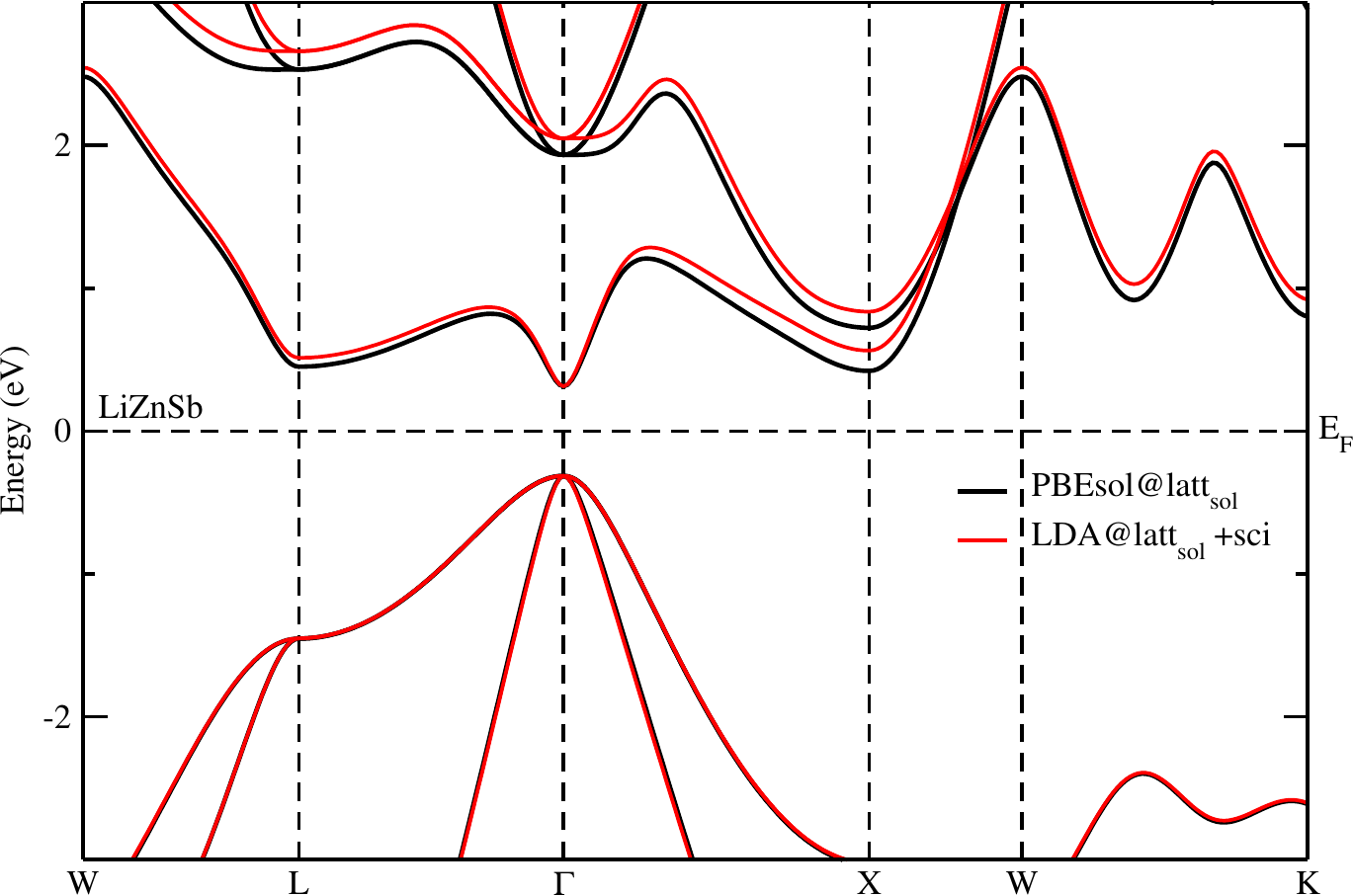}
    \caption{Band structures of LiZnSb calculated using the PBEsol (black) and LDA (red) functionals at the PBEsol-optimized lattice constant along the high-symmetry path $W$--$L$--$\Gamma$--$X$--$W$--$K$. A scissor correction is applied to the LDA bands, and the VBM of both band structures is aligned to highlight the differences in their dispersions.}
    \label{fig:s14}
\end{figure}

\begin{figure}[!htbp]
    \centering
    \includegraphics[width=0.7\columnwidth]{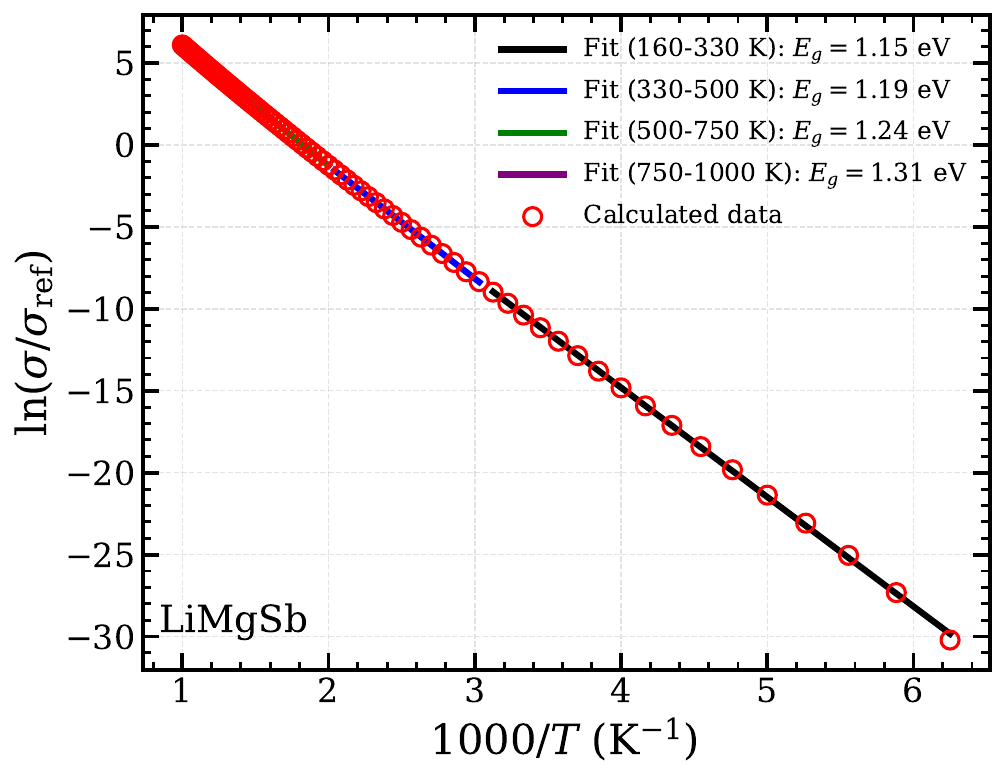}
    \caption{Arrhenius plots of the electrical conductivity, $\sigma$ calculated within CRTA for LiMgSb. The solid lines represent linear fits to the calculated data (red circles).}
    \label{fig:s15}
\end{figure}

\begin{figure}[!htbp]
    \centering
    \includegraphics[width=0.7\columnwidth]{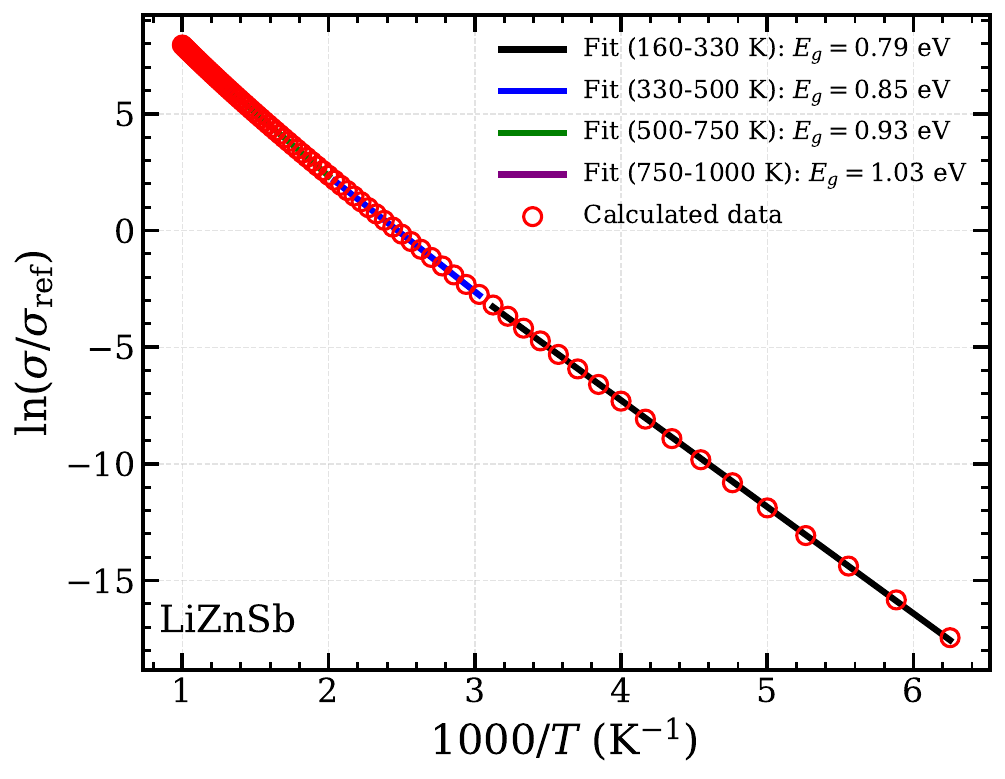}
    \caption{Arrhenius plots of the electrical conductivity, $\sigma$ calculated within CRTA for LiZnSb. The solid lines represent linear fits to the calculated data (red circles).}
    \label{fig:s16}
\end{figure}

% Clear all remaining figures before starting the discussion
%\FloatBarrier

\clearpage

\section{Convergence Tests for $G_0W_0$}
\begingroup
\renewcommand{\arraystretch}{0.85}

\begin{table}[!htbp]
\caption{
Convergence of the $G_0W_0$ band gaps of LiZnSb and LiMgSb with respect to the $\mathbf{q}$-point grid. This convergence test has been performed for PBEsol functional. The indirect ($\Gamma$--X) band gaps are shown.
}
\label{tab:qgrid_convergence}
\begin{ruledtabular}
\begin{tabular}{c c c}
$\mathbf{q}$-grid & LiZnSb (eV) & LiMgSb (eV) \\
\hline
$2\times2\times2$ & 1.35 & 1.91 \\
$4\times4\times4$ & 1.09 & 1.64 \\
$6\times6\times6$ & 2.28 & 2.48 \\
$8\times8\times8$ & 2.24 & 2.49 \\
\end{tabular}
\end{ruledtabular}
\end{table}

\begin{table}[!htbp]
\caption{
Convergence of the $G_0W_0$ band gaps of LiZnSb and LiMgSb with respect to the number of empty states, $N_{\mathrm{empty}}$. The indirect ($\Gamma$--X) band gaps are shown.
}
\label{tab:nempty_convergence}
\begin{ruledtabular}
\begin{tabular}{c c c}
$N_{\mathrm{empty}}$ & LiZnSb (eV) & LiMgSb (eV) \\
\hline
50  & 1.30 & 1.62 \\
60  & 1.36 & 1.62 \\
70  & 1.36 & 1.83 \\
80  & 1.36 & 1.83 \\
90  & 1.36 & 1.83 \\
100 & 1.36 & 1.91 \\
110 & 1.36 & 1.91 \\
120 & 1.36 & 1.91 \\
130 & 1.36 & 1.93 \\
\end{tabular}
\end{ruledtabular}
\end{table}

\begin{table}[!htbp]
\caption{
Convergence of the $G_0W_0$ band gaps of LiZnSb with respect to the number of frequency-grid points, '$nomeg$'. The indirect ($\Gamma$--X) band gaps are shown.
}
\label{tab:nomeg_convergence}
\begin{ruledtabular}
\begin{tabular}{c c}
$N_{\mathrm{omeg}}$ & $\Gamma$--X (eV) \\
\hline
12 & 1.30 \\
14 & 1.31 \\
16 & 1.30 \\
18 & 1.30 \\
20 & 1.30 \\
\end{tabular}
\end{ruledtabular}
\end{table}

\endgroup

\end{document}